\documentclass[12pt]{article}
\usepackage{latexsym}
\usepackage{amsfonts}
\usepackage{amssymb}
\usepackage{tikz}
\usepackage{xcolor}
\usepackage{graphicx}
\usepackage{amsmath}
\usepackage{natbib}
\usepackage[hidelinks,linktoc=all,bookmarksnumbered,hyperfootnotes=false]{hyperref}
\usepackage{cleveref}
\usepackage{placeins} 
\usepackage[letterpaper,top=1in,bottom=1in,left=1in,right=1in]{geometry}
\usepackage{titling}
\usetikzlibrary{arrows.meta}
\usetikzlibrary{shapes}
\usetikzlibrary{calc}
\usetikzlibrary{positioning}
\newtheorem{theorem}{Theorem}

\newtheorem{assumption}{Assumption}

\newtheorem{definition}{Definition}
\newtheorem{example}{Example}

\newtheorem{lemma}{Lemma}

\newtheorem{proposition}{Proposition}
\newtheorem{remark}{Remark}

\newenvironment{proof}[1][Proof]{\noindent \textbf{#1.} }{\  \rule{0.5em}{0.5em}}

\begin{document}

\title{Wealth-Based Majority Rule\\ and Modular Median Mechanisms\thanks{We thank Heqing Huang and Yanlin Jiang for excellent research assistance. We used generative AI, including ChatGPT (OpenAI), to help check and revise proofs, compare our results with related work, and draft, revise, and typeset the manuscript. We directed its use, reviewed its suggestions, and take full responsibility for the paper.}}
\author{Yi-Chun Chen\thanks{%
Department of Economics and Risk Management Institute, National University
of Singapore, Email: ecsycc@nus.edu.sg}\thanksgap{.29em}, C.Y. Cyrus Chu\thanks{%
Institute\ of\ Economics,\ Academia\ Sinica,\ Taipei,\ Taiwan. Email:
cychu@econ.sinica.edu.tw}\enspace and Meng-Yu Liang\thanks{%
Institute\ of\ Economics,\ Academia\ Sinica,\ Taipei,\ Taiwan. Email:\ myliang@econ.sinica.edu.tw.\ } }
\date{\today}
\maketitle

\begin{abstract}
\linespread{1.25}\selectfont
We propose a voting model in which individuals vote for policies that affect their total wealth. Each voter holds a portfolio over the wealth components and prefers alternatives with a higher weighted impact given her portfolio. We show that there is no {strict majority} cycle for any portfolio distribution if and only if the impact vectors satisfy an alignment condition: for every triple of alternatives, the relevant two-dimensional projected preference directions induced by portfolios rotate within a common {closed} half-plane. {Absent ties,} the majority ranking over each triple {then} coincides with that of {every} median portfolio in the angular order. We define the policy dimension—an endogenous notion computed from impact differences—as the minimum number of rank-two single-crossing modules needed to determine all pairwise majority rankings.  Each module supplies one angular coordinate and one median, and {under alignment} the resulting modular median mechanism, which decides every pairwise conflict by the median of its coordinate over coherent reports of a single portfolio, is {group} strategy-proof {for odd electorates with strict preferences}. Alignment is exactly the condition under which such coordinatewise medians assemble into a transitive ranking for every {such electorate.} {{Under alignment, the} policy dimension is never two and is one exactly when all impact vectors lie in a common affine plane or, equivalently, when every set of pairwise compatible conflicts can be covered by a single module.}
\end{abstract}

\clearpage
\begingroup
\renewcommand{\contentsname}{Table of Contents}
\linespread{1.58}\small
\pdfbookmark[1]{\contentsname}{contents}
\tableofcontents
\endgroup
\clearpage

\section{Introduction}
\linespread{1.5}\selectfont

In many political environments, voters do not evaluate alternatives only by ideological distance or by an abstract preference ordering. They also care about how each alternative affects the value of the assets, positions, or economic claims they hold. A homeowner may vote on the location of a public project according to how it changes property values in different neighborhoods. A shareholder may rank regulatory policies according to their effects on different firms. A member of an interest group may support a candidate because the candidate's platform changes the distribution of resources across groups. In such settings, political preferences are partly induced by economic exposure.

This paper studies majority rule in a model of wealth-based preferences. Each alternative is associated with an impact vector, describing how the adoption of that alternative changes the wealth components in the economy. Each voter is characterized by a portfolio vector, describing her exposure to those components. A voter prefers alternative $i$ to alternative $j$ if the portfolio-weighted wealth effect of $i$ exceeds that of $j$. Thus preferences are not unrestricted primitives. They are generated jointly by the economic impact vectors of the alternatives and by the distribution of voter portfolios. Our wealth-based preference specification is a special case of Grandmont's intermediate preferences \citep{Grandmont1978}, with types interpreted as portfolio weights.

Our main question is: when does this wealth-based structure eliminate Condorcet cycles \citep{Condorcet1785}? {In multidimensional spatial models, an agenda setter may be able to move from any status quo to any target through a sequence of majority votes} \citep{McKelvey1976,Schofield1978}. The classical median voter theorem \citep{Black1948} avoids this problem by imposing a one-dimensional order on voters or policies. But in many economic applications there is no natural exogenous line on which all voters or all alternatives can be placed. The relevant dimension is itself induced by the pattern of economic impacts. We therefore ask whether there is a primitive geometric condition on impact vectors that guarantees {acyclicity of the strict majority relation} for every distribution of portfolios.

The answer is a novel notion which we call alignment. For each triple of alternatives, the relevant pairwise comparisons depend only on a two-dimensional plane spanned by the corresponding impact differences. Projecting portfolios onto the dual of this plane gives a distribution of preference directions. Alignment requires these projected directions to lie in a common closed half-plane. Equivalently, the feasible preference directions for the triple span a closed angular interval of length at most $\pi$. This condition {rules out} the possibility that different majorities support $i \succ j$, $j \succ k$, and $k \succ i$.

Our first result shows that the impact vectors are aligned if and only if
{the strict majority relation is acyclic} for every portfolio distribution.
{Under alignment, if almost every voter ranks every pair strictly and no pair splits evenly,} the majority ranking for each triple of alternatives coincides with the ranking
of {every} angle median, a portfolio type whose projected direction {leaves at most half the mass on either side in the angular order} (Theorem~\ref{thm:main}). This result generalizes the
logic of the median voter theorem, but in a distinctly multidimensional way.
{A single voter need not represent the global ranking.} {For each triple, impact differences determine the angular order. The portfolio distribution determines the medians in that order.}

To make this distinction concrete, suppose that three voters have strict
complete rankings, where \(\succ_h\) denotes voter \(h\)'s preference:
\[
d\succ_1 a\succ_1 c\succ_1 b,
\qquad
a\succ_2 d\succ_2 b\succ_2 c,
\qquad
d\succ_3 b\succ_3 a\succ_3 c.
\]
Pairwise majority rule gives the transitive majority ranking
\[
d\succ_M a\succ_M b\succ_M c.
\]
Yet this majority ranking is not any voter's complete ranking.
Locally, however, the median logic is already visible on the triple
\(\{a,b,c\}\): the majority restriction is
\(a\succ_M b\succ_M c\), and voter \(2\)'s restriction is exactly
\(a\succ_2 b\succ_2 c\). {In this aligned example, voter \(2\) lies in the middle of the angular order for this triple.}

Thus alignment delivers coherence of majority preferences, but not a
representative voter theorem. Different triples may have different angle
medians, and the global majority ranking may be assembled from locally
consistent median rankings without coinciding with the complete ranking of
any actual voter. The theorem is therefore a geometric characterization of
when portfolio-induced multidimensional preferences admit majority
aggregation without cycles.

We then use this geometry to define the policy dimension of a wealth-based voting environment. Each aligned rank-two plane induces a local single-crossing order over projected portfolio types---single-crossing in the impact \emph{differences}. A collection of such planes can therefore be viewed as a set of single-crossing modules, each explaining a subset of pairwise majority comparisons. The policy dimension is the minimum number of such modules needed to cover all pairwise impact differences. It is an endogenous dimension: it is computed from the primitive impact vectors, not imposed ex ante on the type space or the policy space.

{Under alignment, the policy dimension is either one or at least three (Proposition~\ref{prop:never_two}). If two aligned planes cover all impact differences, one of them already covers them all.} Call two {pairs of alternatives (\emph{conflicts})} compatible if their impact differences lie in a common aligned rank-two plane. {A single module suffices exactly when the impact vectors lie in a common affine plane or, equivalently, when every set of pairwise compatible conflicts can be covered by a single module.} {Under the conditions of Theorem~\ref{thm:main}(ii), one median portfolio then decides every comparison.} {Our four-alternative example shows why pairwise compatibility alone is insufficient.} The three conflicts involving any one alternative are pairwise compatible {because any two belong to an aligned triple. Yet their impact differences span three dimensions. One module therefore cannot cover them, and Proposition~\ref{prop:never_two} rules out a cover of all conflicts by two modules. Three modules cover all six conflicts, so the bound is sharp.}

{These modules also define a voting mechanism.} Each module supplies a one-dimensional coordinate, the position of a portfolio in the module's angular order. {Consider an odd electorate of at least three voters with strict preferences. Each voter reports a single portfolio, and a median voter in each module decides the conflicts assigned to that module. Alignment is exactly the condition under which these decisions form a transitive ranking for every profile of such reports. Under alignment, the mechanism selects the same Condorcet winner for every cover and assignment and is group strategy-proof} (Theorem~\ref{thm:modular}).

{Each module can use its own single-crossing order even when no single order works for all comparisons.}

 The rest of the paper is organized as follows. Section~\ref{sec:model} introduces the wealth-based model and the geometry of projected portfolio types; Section~\ref{sec:example} develops a leading example illustrating the alignment condition; Section~\ref{sec:anglemedian} proves the alignment characterization and the angle-median representation; Section~5 introduces the policy dimension, {shows why it is never two, gives two equivalent characterizations of the one-module case (Proposition~\ref{prop:never_two})}, and computes it in a four-alternative example; and Section~6 introduces the modular median mechanism and proves that under alignment the mechanism, which selects the Condorcet winner, is group strategy-proof (Theorem~2).

\subsection{Related Literature}\label{subsec:related}

\begingroup\clubpenalty=10000\widowpenalty=10000
\linespread{1.37}\selectfont
{The Condorcet paradox motivates the search for domains on which majority rule is transitive. If an odd number of voters have strict, single-peaked preferences over a common order of alternatives, the median ideal point defeats every other alternative \citep{Black1948}. In multidimensional Euclidean models, \citet{Plott1967} studies the symmetry conditions for a majority winner, and \citet{McKelvey1976,McKelvey1979} shows how the agenda can determine the outcome when no such winner exists. Our model satisfies the intermediateness condition of \citet{Grandmont1978}. If two voters prefer one policy to another, so does any voter who holds a convex combination of their portfolios. Grandmont obtains transitivity under additional restrictions on the distribution of types. With strict single-crossing preferences and an odd electorate, the median voter in the common order of types represents the entire majority ranking \citep{Rothstein1991,GansSmart1996}. Here the median voter can vary across triples, and no voter need represent the majority on all pairs.}

{\citet*{Kartik2024} characterize single-crossing differences in convex environments. They take as given a common, possibly partial, order of types along which the sign of each utility difference is monotone. \citet{KartikKleiner2026} allow the order to vary across pairs of actions. Under their condition of \emph{directional single-crossing differences}, the sign of each utility difference is monotone in a linear index of the type that may depend on the pair. For any two policies in our model, this index is simply the difference between their effects on the voter's wealth. Wealth-based preferences therefore satisfy directional single crossing for every specification of impacts, including those that admit majority cycles. What matters for majority rule is how the three comparisons within a triple fit together. Theorem~\ref{thm:main} shows that alignment is necessary and sufficient for acyclicity of the strict majority relation for every portfolio distribution. Under alignment, the three comparisons share an angular order derived from the impact differences. In the absence of ties, every median in that order represents the majority on the triple.}

\linespread{1.30}\selectfont
{Following \citet{CaplinNalebuff1988,CaplinNalebuff1991}, \citet{Gans2026} takes the dimension of voter heterogeneity as given and varies the supermajority quota. Under single crossing in each characteristic, he asks when one voter type endorses every successful challenge, leaving its ideal policy unbeaten even without alignment.%
\footnote{An earlier version (\href{https://arxiv.org/abs/2611.38030v1}{arXiv:2611.38030v1}) characterizes when majority rule is transitive for every tie-free electorate (Proposition~S.1). For affine utilities, it gives a single-index characterization when policy intercepts vary freely or types range over all of $\mathbb{R}^k$ (Proposition~2).}
We fix the rule at simple majority and derive the policy dimension from the impact vectors that generate wealth-based preferences. Alignment rules out cycles for every electorate while allowing the angle median to vary across triples. It also implies that the policy dimension is either one or at least three (Proposition~\ref{prop:never_two}).}

{How many aligned planes are needed to decide all pairwise comparisons? \citet{WuWu2025} also derive a notion of political dimension, asking how many dimensions are needed to represent disagreement among ideologies. Our starting point is the effect of each policy on the different components of wealth.{\footnote{{For another setting in which economic interests determine majority preferences, see \citet{roy2019majoritarian}, who study the provision of public information in a Cournot oligopoly.}}} A single aligned plane can supply a common order for several triples. It can also accommodate two comparisons that have no alternative in common. The policy dimension is the minimum number of aligned planes needed to cover all impact differences. A change in the distribution of portfolios can change the majority ranking while leaving this dimension unchanged. The dimension is one exactly when the impact vectors lie in a common affine plane or, equivalently, when every set of pairwise compatible conflicts can be covered by a single module. Even with four policies and three wealth components, the policy dimension can be either one or three.}

{Our mechanism draws on two strands of the literature on strategy-proof voting. \citet{Moulin1980} studies generalized median rules for single-peaked preferences. \citet{SaporitiTohme2006} and \citet{Saporiti2009TE} study incentives under single crossing. In multidimensional extensions of generalized median rules, each median determines a coordinate of the chosen alternative \citep{BorderJordan1983,BarberaGulStacchetti1993,GershkovMoldovanuShi2020}. In our mechanism, the coordinates record a voter's positions in the orders induced by the aligned planes. Each voter reports a single portfolio, which determines all of these positions. The median voter in each order decides the comparisons assigned to that order. For an odd electorate of strict voters, these decisions reproduce the pairwise majority comparisons of the same electorate. Under alignment they select the Condorcet winner at every report profile, which gives group strategy-proofness (Theorem~\ref{thm:modular}). Section~\ref{subsec:minmsg} develops the comparison with generalized median voter schemes.}
\par\endgroup

\clearpage
\linespread{1.48}\selectfont
\section{Model}

\label{sec:model}

\subsection{Alternatives, Voters, and Portfolios}

There are $N\geq 3$ alternatives, forming the set $A=\{1,\ldots,N\}$. Separately, the economy has $n\geq 2$ primitive wealth components, indexed by $\{1,\ldots,n\}$; the number of components $n$ need not equal the number of alternatives $N$. Each voter has a type represented by a portfolio over the wealth components,

\begin{equation*}
\theta=(\theta_1,\ldots,\theta_n)\in\Theta,
\qquad
\Theta:=\left\{\theta\in\mathbb{R}^n_+:\sum_{s=1}^n\theta_s=1\right\},
\end{equation*}
where $\theta_s$ is the share of the voter's wealth exposed to component $s$. Let $\{e^s\}_{s=1}^n$ denote the degenerate portfolios that place all weight on a single component.

The electorate is summarized by a probability measure $F$ on $\Theta$. Equivalently, if voters are drawn from an underlying voter space, $F$ is the distribution of their portfolio types. We allow $F$ to be arbitrary, including distributions with atoms, unless otherwise stated. Majority comparisons are computed with respect to $F$.\footnote{%
The analysis is static: the impact vectors $\{\Delta p_{i}\}_{i\in A}$ and the portfolio distribution $F$ are those prevailing at the time of the vote. In applications both evolve---an adopted policy changes wealth, and portfolios are rebalanced in response---so that a dynamic treatment would let impacts and portfolios co-move across periods, with today's outcome shifting tomorrow's electorate. We read the present model as the within-period problem, and a dynamic environment as a sequence of such problems. {We leave the feedback between them for future work.}}

\subsection{Impact Vectors and Wealth-Based Preferences}

Each alternative $i$ induces a vector of wealth impacts
\begin{equation*}
\Delta p_{i}=(\Delta p_{i1},\ldots,\Delta p_{in})\in\mathbb{R}^{n},
\end{equation*}
where $\Delta p_{is}$ is the change in wealth component $s$ generated by
selecting alternative $i$. For each pair $i,j$ of alternatives, define the impact-difference vector
\begin{equation*}
\Delta_{ij}:=\Delta p_{i}-\Delta p_{j}.
\end{equation*}

A voter with portfolio $\theta$ strictly prefers $i$ to $j$ whenever
\begin{equation*}
i\succ_{\theta}j \quad\Longleftrightarrow\quad\theta\cdot\Delta_{ij}>0.
\end{equation*}
Thus preferences are induced from $\bigl((\Delta p_{i})_{i\in A},\,\theta\bigr)$ and are linear in
portfolio shares.{\footnote{{Every affine utility on the portfolio simplex has this form. Since $\mathbf{1}\cdot\theta=1$ for $\mathbf{1}=(1,\ldots,1)$, we have $v_i\cdot\theta+w_i=(v_i+w_i\mathbf{1})\cdot\theta$.}}}

{The link with directional single crossing in Section~\ref{subsec:related} also helps explain the linear specification. Suppose expected utility over lotteries on the alternatives is differentiable in portfolio shares and every lottery comparison satisfies directional single crossing. Assume that the utility differences span at least three dimensions as functions of the portfolio and that all types strictly prefer one fixed lottery to another. Proposition~6 of \citet{KartikKleiner2026} then gives an affine representation, hence a wealth-based one. Section~\ref{sec:compute_mstar} discusses the case in which two functions span the utility differences.}

\subsection{Majority Preferences}

The majority strictly prefers $i$ to $j$ if
\begin{equation*}
F_{i\succ j}
:=
\int_{\{\theta:\,\theta\cdot\Delta_{ij}>0\}} dF(\theta)
>
\tfrac12 .
\end{equation*}

{%
The strict majority relation is \emph{acyclic} if it contains no directed cycle of any length. When every pair has a strict majority, it is a tournament, and acyclicity, transitivity and the absence of a directed triangle are equivalent. With incomplete comparisons these conclusions must be distinguished. A directed triangle on $T=\{i,j,k\}$ occurs when}
\begin{equation*}
F_{i\succ j}>\tfrac12,
\qquad
F_{j\succ k}>\tfrac12,
\qquad
F_{k\succ i}>\tfrac12,
\end{equation*}
{or when all three comparisons are reversed.}

\subsection{Geometry of Portfolio Projections}
\label{subsec:geometry}

Fix a triple $T=\{i,j,k\}$. To introduce coordinates on the relevant
two-dimensional comparison plane, choose an ordering $\tau=(i,j,k)$ and define
\begin{equation*}
S_T
:=
\operatorname{span}\{\Delta_{ij},\Delta_{jk}\}
\subset \mathbb{R}^n .
\end{equation*}
The subspace $S_T$ does not depend on the ordering used to represent the
triple: changing the ordering only replaces $(\Delta_{ij},\Delta_{jk})$ by
another basis of the same plane. The ordered triple $\tau$ therefore serves
only as a coordinate chart. \footnote{When an ordered triple appears as a subscript, we suppress the parentheses and commas, writing e.g.\ $\theta_{ijk}$ and $e^{s}_{ijk}$ for $\theta_{(i,j,k)}$ and $e^{s}_{(i,j,k)}$.}
Throughout, unless otherwise stated, $S_T$ is taken to be two-dimensional: for any chart $\tau=(i,j,k)$ of $T$, the vectors $\Delta_{ij}$ and $\Delta_{jk}$ are linearly independent, so that $(\Delta_{ij},\Delta_{jk})$ is a basis of $S_T$ and the pair of coordinates below is well defined. If instead the relevant impact differences are collinear, then comparisons within $T$ are effectively one-dimensional and majority rule on $T$ is trivially transitive.

Given the chart $\tau=(i,j,k)$, each portfolio $\theta$ induces a linear
functional on $S_T$, represented in this chart by
\begin{equation*}
\theta_\tau
:=
(\theta\cdot\Delta_{ij},\,\theta\cdot\Delta_{jk})
\in \mathbb{R}^2 .
\end{equation*}
Thus {the preferences of each voter with nonzero projection} over $T$ correspond to a direction in the
two-dimensional dual plane $S_T^*$ governing pairwise comparisons within the
triple. Let $\mu_\tau$ denote the distribution of $\theta_\tau$ induced by $F$.
When no confusion can arise, we write $\mu_T$ for this projected distribution,
with the understanding that a chart $\tau$ has been fixed only to provide
coordinates.

\subsection{Alignment}
\label{subsec:alignment}

For each triple $T=\{i,j,k\}$, let $S_T^*$ be the dual of the policy-difference
plane $S_T$. Fix any chart $\tau=(i,j,k)$ and let $e^s_\tau$ denote the
coordinate representation of the degenerate portfolio $e^s$ in $S_T^*$:
\begin{equation*}
e^s_\tau
:=
(e^s\cdot\Delta_{ij},\,e^s\cdot\Delta_{jk})
\in \mathbb{R}^2 .
\end{equation*}

\begin{definition}[Alignment]
\label{def:alignment}
The impact vectors are \emph{aligned} if, for every triple $T=\{i,j,k\}$, the
projected extreme portfolios in $S_T^*$ are contained in a common closed
half-plane through the origin. Equivalently, for any chart $\tau=(i,j,k)$, there exists a nonzero
vector
\begin{equation*}
  h _\tau\in\mathbb{R}^2
\end{equation*}
such that
\begin{equation*}
e^s_\tau\cdot   h _\tau \ge 0
\qquad
\text{for all } s\in\{1,\ldots,n\}.
\end{equation*}
\end{definition}

The definition is independent of the chosen chart $\tau$. A different ordering
of the same triple only changes the coordinate basis of the same dual plane
$S_T^*$, and hence preserves the geometric property of containment in a closed
half-plane.

Recall from Section~\ref{subsec:geometry} that the policy-difference plane
$S_T=\operatorname{span}\{\Delta_{ij},\Delta_{jk}\}$ is taken to be
two-dimensional, i.e.\ $\Delta_{ij}$ and $\Delta_{jk}$ are linearly independent.
In this nondegenerate case, alignment is equivalent to containment of the
projected extreme portfolios $\{e^s_\tau\}_s$ in a closed half-plane of
$S_T^*$ through the origin, equivalently {the directions of all nonzero projections lie in} a closed angular interval of length at most $\pi$. Thus alignment imposes, for each $T$, the existence of a
triple-specific separating direction   $h_\tau$  that places all extreme projected
portfolios on the same side of some line through the origin.{\footnote{{If types ranged over all of $\mathbb{R}^n$, as in Proposition~5 of \citet{KartikKleiner2026}, the projection for every nondegenerate triple would fill its dual plane. No closed half-plane through the origin could contain it, and some distribution of types would generate a majority cycle.}}}

Because any portfolio can be written as
$\theta=\sum_{s=1}^n \theta_s e^s$ with $\theta_s\ge 0$, linearity
gives
\begin{equation*}
\theta_\tau
=
\sum_{s=1}^n \theta_s e^s_\tau .
\end{equation*}
Hence the triple-specific version of alignment is equivalent to the following
geometric characterization.

\begin{lemma}[Extreme-ray characterization]
\label{lem:extreme}
For a fixed triple $T=\{i,j,k\}$ and any chart $\tau=(i,j,k)$, the following
statements are equivalent:
\begin{enumerate}
\item[(a)] Alignment holds for $T$ in the sense of Definition~\ref{def:alignment}.

\item[(b)] There exists a nonzero   $h_\tau\in\mathbb{R}^2$ such that
 \[
\theta_\tau\cdot   h _\tau\ge 0
\qquad
\text{for all portfolios } \theta\in\Theta .
\]
\end{enumerate}
\end{lemma}

\noindent
In particular, alignment does \emph{not} require a single global direction
valid for all triples; the separating direction may vary across triples. For
$T=\{i,j,k\}$, the indifference hyperplanes associated with the comparisons
$(i,j)$, $(j,k)$, and $(k,i)$ are three distinct lines through the origin in
the dual plane $S_T^*$. These three lines partition the plane into six angular
sectors, each corresponding to one of the six possible strict orderings of $T$.
Writing $U_{ij}$ for the open half-plane of directions supporting $i\succ j$
{(including directions that tie either alternative with the third while $i$ beats $j$)}, a
Condorcet cycle in the orientation $i\succ j\succ k\succ i$ arises precisely
when all three half-planes carry majority mass,
\[
\mu_T(U_{ij})>\tfrac12,\qquad \mu_T(U_{jk})>\tfrac12,\qquad \mu_T(U_{ki})>\tfrac12 .
\]
Merely placing positive mass on the sectors that realize the cyclic orientation
(those supporting $i\succ j\succ k$, $j\succ k\succ i$, and $k\succ i\succ j$) is
not by itself sufficient, since these majority thresholds may still
fail.

\subsection{Angle Medians}

{Fix an aligned triple and a certificate $h_\tau$. Order nonzero projected directions by their counterclockwise angle $\varphi_T\in[0,\pi]$ from $-h_\tau^\perp$, where $(x,y)^\perp=(-y,x)$. The two endpoints are distinct in this order. We use angle medians when the zero projection has zero mass, as under \textup{(G)} below.}

\begin{definition}[Angle Median]\label{def:anglemedian}
{A portfolio $\theta^*$ with nonzero projection is an angle median for $T$ if, writing $q=\varphi_T(\theta^*)$,
\[
 F\{\theta:\varphi_T(\theta)<q\}\le\tfrac12,
 \qquad F\{\theta:\varphi_T(\theta)>q\}\le\tfrac12.
\]}
\end{definition}

{The feasible directions are the intersection of the unit circle with the closed, finitely generated cone of projected vertices. Indeed, normalizing the coefficients of a nonzero conic combination gives a portfolio with that direction. The feasible angles thus form a compact interval, so the lower half-quantile is attained by a portfolio. Several portfolios may induce the same median direction, and the median direction itself need not be unique. Different triples may have different medians.}

\begin{assumption}[Angle median]\label{ass:median}
For every triple $T$, the set of angle medians (Definition~\ref{def:anglemedian}) is nonempty, and every angle median induces the same strict ranking of the three alternatives.
\end{assumption}
{We invoke Assumption~\ref{ass:median} only for the median representation. Condition~\textup{(G)} in Section~\ref{sec:anglemedian} concerns individual indifferences. Under alignment and \textup{(G)}, Assumption~\ref{ass:median} is equivalent to excluding aggregate ties, as shown in Section~\ref{subsec:msg}.}

\clearpage
\linespread{1.6}\selectfont
\section{A Leading Example: Economic Interpretation and Geometric Mechanics}
\label{sec:example}

This section develops a three-location park example that illustrates the
economic meaning of alignment and the geometric mechanics behind the main
theorem. The example is deliberately kept at the level of one triple. It shows
how the alignment condition arises from simple economic primitives, namely the
pattern of price spillovers across possible park locations.

The four-alternative example used later in the paper is collected in
Example~\ref{ex:policy_ex2}. That example illustrates the same geometric ideas
in an environment where four alternatives share only three wealth components and is also used to compute the policy
dimension.

\begin{example}[Park locations and spillover alignment]
\label{ex:park}
There are three potential locations \(a,b,c\) at which a park may be built.
The example studies how price spillovers across locations determine whether
the induced impact vectors are aligned.
\end{example}

In this example, the alternatives are the park locations,
\[
A=\{a,b,c\},
\]
and the wealth components are the property values at the same three locations.
Thus, in this example only, the alternatives and the wealth components are
indexed by the same location labels. If the park is constructed at alternative
$i\in A$, the percentage price change of properties at wealth component
$s\in\{a,b,c\}$ is denoted by $\Delta p_{is}$. We impose two assumptions:

(i) On-site construction yields the largest appreciation: $\Delta p_{ii}=\kappa$.
(ii) Cross-site impacts are symmetric: $\Delta p_{ij}=\Delta p_{ji}$ for $%
i\neq j$. Let
\begin{equation*}
\alpha=\Delta p_{bc},\qquad\beta=\Delta p_{ac},\qquad\gamma=\Delta p_{ab},
\end{equation*}
and assume
\begin{equation*}
\alpha\le\beta\le\gamma\le \kappa.
\end{equation*}
\noindent This ordering is without loss of generality for exposition; the
resulting alignment condition is symmetric in $(\alpha,\beta,\gamma)$.
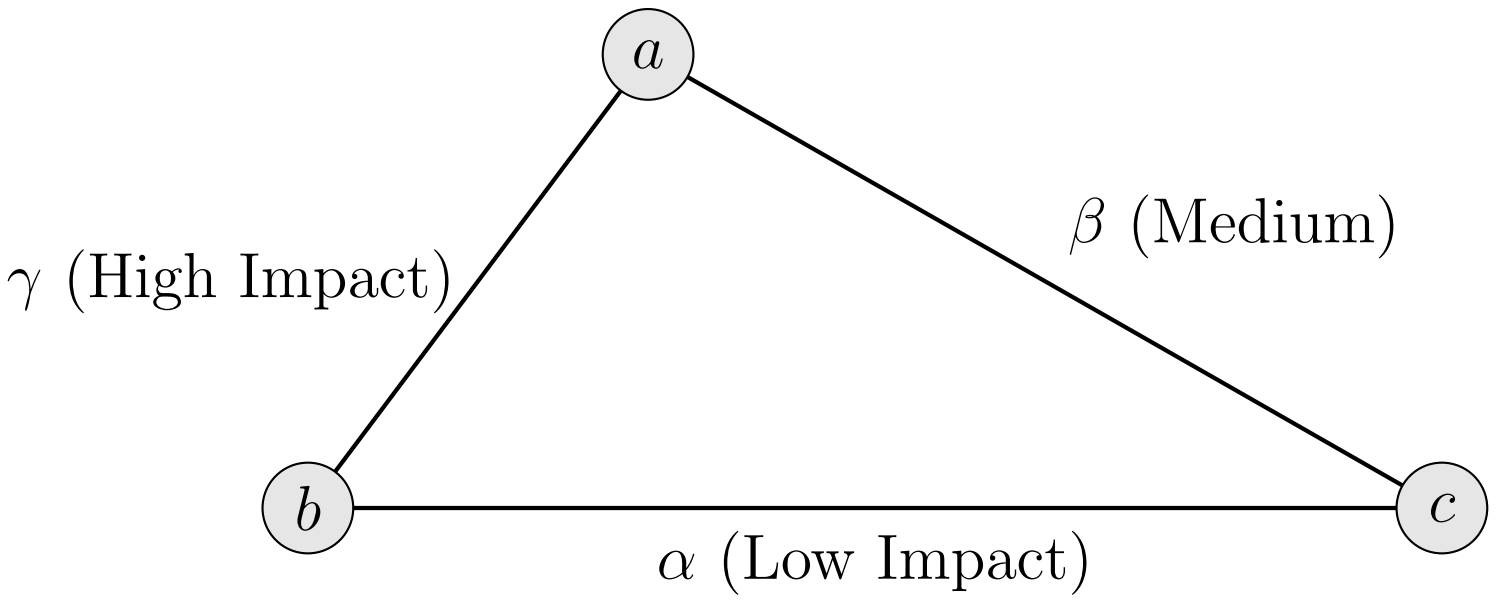
\begin{figure}[ht]
\centering
\begin{tikzpicture}[scale=1.5, auto]
    \coordinate (B) at (0,0);
    \coordinate (A) at (1.5, 2.0);  
    \coordinate (C) at (5.0, 0);    

    \draw[thick] (A) -- (B) node[midway, left] {$\gamma$ (High Impact)};
    \draw[thick] (B) -- (C) node[midway, below] {$\alpha$ (Low Impact)};
    \draw[thick] (A) -- (C) node[midway, above right] {$\beta$ (Medium)};

    \node[circle, fill=black!10, draw, inner sep=2pt, minimum size=0.6cm] at (A) {$a$};
    \node[circle, fill=black!10, draw, inner sep=2pt, minimum size=0.6cm] at (B) {$b$};
    \node[circle, fill=black!10, draw, inner sep=2pt, minimum size=0.6cm] at (C) {$c$};

    \node[align=center] at (2.5,-0.5) {
    };
\end{tikzpicture}
\caption{The configuration of park locations. Edges represent spillover benefits $\Delta p_{ij}$. {Shorter edges indicate higher spillover (a larger pairwise impact $\Delta p_{ij}$).}}
\label{fig:triangle}
\end{figure}

Figure~1 depicts these parameters, where shorter edges represent larger
price impacts. For the triple $T=\{a,b,c\}$, choose the ordered chart
$\tau=(a,b,c)$. The relevant impact-difference vectors are
\begin{align*}
\Delta_{ab} &=(\kappa-\gamma,\ \gamma-\kappa,\ \beta-\alpha), \\[3pt]
\Delta_{bc} &=(\gamma-\beta,\ \kappa-\alpha,\ \alpha-\kappa),
\end{align*}
and similarly
\begin{equation*}
\Delta_{ac}=\Delta_{ab}+\Delta_{bc}
\qquad
\text{equivalently, }\quad
\Delta_{ca}=-(\Delta_{ab}+\Delta_{bc}).
\end{equation*}
With respect to the chart $\tau=(a,b,c)$, projecting degenerate portfolios
onto the dual plane $S_T^*$ yields {the three projected vectors}
\begin{equation*}
e^a  _{abc} =(\kappa-\gamma,\ \gamma-\beta)',
\qquad
e^b  _{abc} =(\gamma-\kappa,\ \kappa-\alpha)',
\qquad
e^c  _{abc} =(\beta-\alpha,\ \alpha-\kappa)'.
\end{equation*}

\filbreak
The impact vectors for $T$ are aligned iff there exists a nonzero
separating direction   $h_\tau\in\mathbb{R}^2$ such that
 \begin{equation*}
e  ^s_{abc} \cdot   h_\tau \ge 0
\qquad
\text{for all }   s \in\{a,b,c\}.
\end{equation*}
Equivalently, alignment holds iff {the three projected vectors}
  $e^a_{abc}$, $e^b_{abc}$, and $e^c_{abc}$  lie in a common closed
half-plane through the origin of the dual plane $S_T^*$.

Write
\begin{equation*}
\theta  _{abc}
 =
(\theta\cdot\Delta_{ab},\,\theta\cdot\Delta_{bc})
\in\mathbb{R}^2
\end{equation*}
for the coordinates of the projected portfolio in the chart $\tau=(a,b,c)$,
with respect to the basis $(\Delta_{ab},\Delta_{bc})$ of
\begin{equation*}
S_T:=\operatorname{span}\{\Delta_{ab},\Delta_{bc}\}.
\end{equation*}
For any $x=(x_1,x_2)\in\mathbb{R}^2$, let
$x^\perp:=(-x_2,x_1)$ denote the $90^\circ$ counterclockwise rotation. A direct computation shows
{that the three vectors lie} in a common closed half-plane iff
\begin{equation*}
e^b  _{abc} \cdot (e^c  _{abc} )^\perp \ge 0,
\end{equation*}
which is equivalent to the simple inequality
\begin{equation*}
\kappa+\alpha \le \beta+\gamma .
\end{equation*}

\begin{figure}[ht]
\centering
  \begin{tikzpicture}[scale=1.2, >=Latex, font=\sffamily\small]

    \draw[step=1.0, gray!20, thin] (-3.5,-3.5) grid (3.5,3.5);
    \fill[black!15] (1,.25) -- (-1,2.75) -- (1.5,-2.75) -- cycle;
    \draw[->, thick, black!75] (0,-3.5) -- (0,3.5) node[above] {$y: a \sim b$};
    \draw[->, thick, black!75] (-3.5,0) -- (3.5,0) node[right] {$x: b \sim c$};

    \draw[dashed, thick, black] (-3,3) -- (3,-3) node[below right] {$c \sim a$};

    \draw[->, ultra thick, black] (0,0) -- (1,.25) node[above right] {$e_{abc}^a$};
    \draw[->, ultra thick, black] (0,0) -- (-1,2.75) node[above] {$e_{abc}^b$};
    \draw[->, ultra thick, black] (0,0) -- (1.5,-2.75) node[right] {$e_{abc}^c$};

    \tikzset{lbl/.style={fill=black!80, text=white, inner sep=3pt, anchor=center, font=\bfseries}}
    \tikzset{lbl-light/.style={fill=black!23, text=black, inner sep=3pt, anchor=center, font=\bfseries}}

    \node[lbl] at (2.5, 2.5) {abc};

    \node[lbl] at (-1.5, 2.5) {bac};
    \node[lbl-light] at (-3, 1) {bca};      

    \node[lbl-light] at (-3, -2.5) {cba};

    \node[lbl] at (2.5, -1.5) {acb};      
    \node[lbl] at (1, -3) {cab};


\end{tikzpicture}
 \caption{Geometric characterization of alignment for the triple $\{a,b,c\}$. {Here $(\kappa,\gamma,\beta,\alpha)=(2.75,1.75,1.5,0)$. The shaded triangle} is the convex hull of {the three projected vertices }$e^a_{abc},e^b_{abc},e^c_{abc}$. Under alignment, the projected portfolio support lies in a common half-plane, so the shaded convex hull can intersect at most four ranking regions, inducing at most four strict preferences: $bac$, $abc$, $acb$, and $cab$.}
\label{fig:dual_plane}
\end{figure}
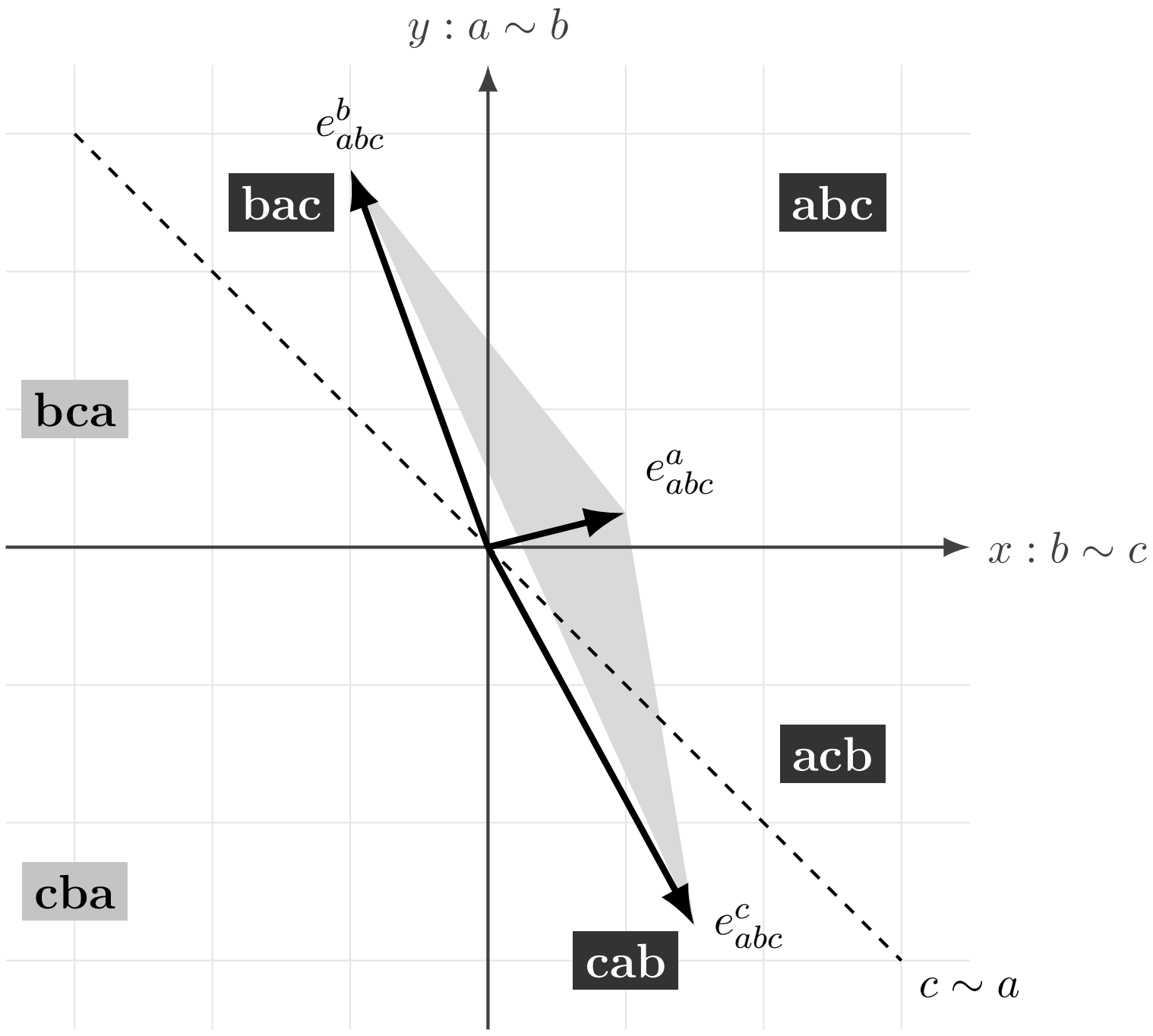

Figure~2 illustrates the geometry of the triple $\{a,b,c\}$ in the dual
plane. Each pair $(i,j)$ induces an indifference hyperplane $%
\theta\cdot(\Delta p_{i}-\Delta p_{j})=0$, represented as a line through the
origin. These three lines partition the plane into six angular sectors
corresponding to the six strict orders over $\{a,b,c\}$. A Condorcet cycle
arises precisely when the portfolio distribution places majority mass on each of the comparisons $a\succ b$, $b\succ c$, {and $c\succ a$, or on all three reverse comparisons.} Alignment rules
out this configuration: all projected portfolio directions must lie within a
single closed half-plane, i.e., a closed angular interval of length at most $\pi$. For the present economic
structure, alignment holds if and only if
\begin{equation*}
\kappa+\alpha\le\beta+\gamma.
\end{equation*}

\newpage
{Alignment therefore depends on the on-site premium $\kappa-\gamma$ relative to the spillover gap $\beta-\alpha$. When the premium exceeds this gap, some portfolio distributions generate cycles. When it is at most the gap, alignment holds. Even a small positive premium can violate alignment if $\beta=\alpha$.}

\clearpage
\linespread{1.50}\selectfont
\section{Main Result}

\label{sec:anglemedian}

This section characterizes when majority rule over wealth-based preferences
{has an acyclic strict majority relation.} The central geometric requirement is \emph{alignment}: for
each triple $T=\{i,j,k\}$, the projected portfolio directions must lie
inside a single closed half-plane of the dual space $S_T^{\ast}$. Throughout
this section, whenever a triple $T=\{i,j,k\}$ is considered, we fix an
ordered chart $\tau=(i,j,k)$ and identify $S_T^{\ast}$ with $\mathbb{R}^{2}$
using the ordered dual basis corresponding to $(\Delta_{ij},\Delta_{jk})$.
This choice fixes the counterclockwise orientation used below to define
angular orders and strict single-crossing.

In this chart, alignment is equivalent, by Lemma~\ref{lem:extreme}, to the
existence of a vector   $h_{\tau}\neq 0$  such that every extreme projection
$e^{s}_{\tau}$ satisfies
\begin{equation*}
e^{s}_{\tau}\cdot   h _{\tau}\ge 0
\qquad
\text{for all } s\in\{1,\ldots,n\}.
\end{equation*}
In other words, all feasible projected portfolio directions for the triple
{lie inside a closed angular interval of length at most $\pi$.}

{For attainable strict rankings, alignment is equivalent to the value restriction of \citet{Sen1966}. Write $h_\tau=(h_1,h_2)$. The coefficients of the three impacts in $h_1\Delta_{ij}+h_2\Delta_{jk}$ sum to zero. After normalization and relabeling, the condition becomes $\Delta p_i\geq t\Delta p_j+(1-t)\Delta p_k$ componentwise, or the reverse, for some $t\in[0,1]$. No strict ranking places $i$ last in the first case or first in the second. If alignment fails on a triple, the projection contains a neighborhood of the origin, so all six rankings are attainable (see the proof of Theorem~\ref{thm:main}).}

{The following tournament observation is useful for strict electorates of odd size. For arbitrary distributions, Appendix~\ref{app:proofs} proves acyclicity under alignment by preserving all strict majority comparisons in an odd electorate of strict voters.}

\begin{lemma}
{If a strict majority tournament} contains a cycle over some subset of
at least three alternatives, then it contains a cycle over a triple.
\end{lemma}
{\noindent Indeed, in the absence of a directed triangle, $i\succ j$ and $j\succ k$ force $i\succ k$ by completeness and asymmetry. A transitive tournament has no cycle.}

Let $\{e^{s}_{\tau}\}_{s=1}^{n}$ denote the projections of the
degenerate portfolios onto $S_T^{\ast}$, expressed in the chart $\tau$. To
compare directions in this plane, define for any nonzero vectors
$x,y\in\mathbb{R}^{2}$ the counterclockwise angle
\begin{equation*}
\rho\langle x,y\rangle\in[0,2\pi),
\end{equation*}
measured from $y$ to $x$, and recall that
$x^{\perp}:=(-x_2,x_1)$ denotes the counterclockwise orthogonal direction of
$x$.

{Fix the certificate of Definition~\ref{def:anglemedian}. Choose a component whose nonzero projection comes first in the angular order, breaking ties arbitrarily. Thus}
\begin{equation*}
s^{\ast}{\;\in\;}\arg\min_{\substack{s\in\{1,\ldots,n\}:\\ e^{s}_{\tau}\neq 0}}\rho\big\langle %
e^{s}_{\tau},\,-(  h _{\tau})^{\perp}\big\rangle.
\end{equation*}

{Each nonzero projection $\theta_\tau$ can equivalently be indexed relative to this baseline by}
\begin{equation*}
\theta\;\mapsto\;\rho\!\left\langle
\theta_{\tau},\,e^{s^{\ast}}_{\tau}\right\rangle .
\end{equation*}
{This induces a complete preorder on portfolios with nonzero projections, tying those on the same ray.} Thus, while %
\citet{Kartik2024} posit an exogenous partial order $(\Theta,\leq)$ over
types, our type ordering is endogenous and determined by the geometry of
impact vectors in each triple. We also define an ordering of the
alternatives within the triple $T$. Since the {baseline ray} $%
e^{\,s^{\ast}}_{\tau} $ corresponds to the projected direction of the
degenerate portfolio $e^{s^{\ast}}$, the sign of $e^{s^{\ast}}\!\cdot\!%
\Delta_{ll^{\prime}}$ reflects how this baseline voter ranks the pair $%
(l,l^{\prime})$. Accordingly, we write
\begin{equation*}
l \succ^{s^{\ast}}_{T} l^{\prime}\quad\Longleftrightarrow\quad
e^{s^{\ast}}\cdot\Delta_{ll^{\prime}}>0,
\end{equation*}
meaning that, according to the degenerate portfolio type $e^{s^{\ast}}$, the
alternative $l$ is strictly preferred to $l^{\prime}$. This alternative
index ordering is therefore the ranking induced by the baseline voter $%
e^{s^{\ast}}$ and is specific to the triple $T$.

\begin{definition}[Strict Single-Crossing]
\label{def}
Fix a triple $T$, with ordered chart $\tau$, and  a baseline component
$s^{\ast}$, and recall the induced ranking $\succ^{s^{\ast}}_{T}$ defined just above. The projected portfolios
$\{\theta_{\tau}\}_{\theta \in\Theta}$ satisfy \emph{strict single-crossing}
(with respect to $s^{\ast}$) {if for any $\theta,\theta^{\prime}\in\Theta$ with nonzero projections} {satisfying}
\begin{equation*}
\rho\!\left\langle \theta_{\tau},e^{s^{\ast}}_{\tau}\right\rangle \;<\;
\rho\!\left\langle \theta_{\tau}^{\prime},e^{s^{\ast}}_{\tau}\right\rangle ,
\end{equation*}
and for any ordered pair $l \succ^{s^{\ast}}_{T} l^{\prime}$, we have
\begin{equation*}
\theta\cdot\Delta_{l^{\prime}l}\geq0\quad\Longrightarrow\quad
\theta^{\prime}\cdot\Delta_{l^{\prime}l}>0.
\end{equation*}
\end{definition}

{For a comparison strict at the baseline, its indifference line meets the feasible arc in at most one direction. Two intersections would require antipodal endpoints and hence indifference at the baseline. Thus the comparison can switch only once, as in the single-crossing argument of \citet{GansSmart1996}. The proof below also covers comparisons tied at the baseline.}

For the angle-median representation we use a genericity condition on the distribution,
\[\textup{(G)}\qquad F\{\theta:\theta\cdot\Delta_{ij}=0\}=0\quad\text{for every pair }i\neq j,\]
{so almost every portfolio ranks every pair strictly. We now state our main result.}

\begin{theorem} \label{thm:main}
 (i) The impact vectors among the $N$ alternatives are aligned if and only if,
for every portfolio distribution $F$, the strict majority relation {is acyclic}.

(ii) {If the impact vectors are aligned and condition}~\textup{(G)} and Assumption~\ref{ass:median} hold, then for every triple $\{i,j,k\}$ the strict majority relation is transitive and coincides with the ranking of {every angle median of the triple}.
\end{theorem}

\medskip
\noindent
The preceding theorem is a local median theorem, not a representative-voter
theorem.  Example~\ref{ex:policy_ex2} illustrates this point and also
prepares the policy-dimension calculation in Section~\ref{subsec:policy_ex2}.  Its two lessons
are distinct.  First, on each triplet plane, the majority ranking is
represented by an actual angle-median voter.  Second, because the relevant
triplet plane changes with the triple, these local medians need not be the
restrictions of one global representative voter.

The example also clarifies the scope of alignment.  Alignment is imposed
triple by triple, on planes of the form
\[
S_T=\operatorname{span}\{\Delta_{ij},\Delta_{jk}\},
\qquad T=\{i,j,k\},
\]
not on every two-dimensional plane spanned by arbitrary pairwise conflicts.
Thus an interior crossing between two indifference lines in the original
portfolio simplex need not violate Theorem~1.  In the example below, the
lines for \(bc\) and \(ad\) cross in the simplex, but these two conflicts do
not belong to a common three-alternative restriction.  The crossing becomes
relevant only later, when we ask whether conflicts drawn from different
triples can be bundled into one common single-crossing module.

\begingroup\postdisplaypenalty=10000
\begin{example}[Four Alternatives]
\label{ex:policy_ex2}
Let
\[
A=\{a,b,c,d\},
\qquad
\Theta=\{(x,y,1-x-y):x\geq 0,\ y\geq 0,\ x+y\leq 1\}\subset\mathbb R^3 .
\]
The impact vectors are
\[
\Delta p_a=\left(-\frac{2}{5},\frac{23}{10},\frac{23}{5}\right),
\qquad
\Delta p_b=\left(\frac{7}{10},-\frac{3}{10},-\frac{3}{10}\right),
\]
\[
\Delta p_c=(0,0,0),
\qquad
\Delta p_d=\left(-\frac{1}{10},\frac{8}{5},\frac{49}{10}\right).
\]
\end{example}

For $\theta=(x,y,1-x-y)$ the induced payoffs are
\[
\theta\cdot\Delta p_{a}=\tfrac{23}{5}-5x-\tfrac{23}{10}y,\qquad
\theta\cdot\Delta p_{b}=x-\tfrac{3}{10},\qquad
\theta\cdot\Delta p_{c}=0,\qquad
\theta\cdot\Delta p_{d}=\tfrac{49}{10}-5x-\tfrac{33}{10}y,
\]
so the six pairwise indifference lines in the $(x,y)$-simplex are $x=\tfrac{3}{10}$ (conflict $bc$), $y=\tfrac{3}{10}$ ($ad$), $60x+23y=49$ ($ab$), $50x+23y=46$ ($ac$), $60x+33y=52$ ($bd$), and $50x+33y=49$ ($cd$); see Figure~\ref{fig:xy-simplex-lines}. All six lines meet the simplex, but the only intersection of two of them in its interior is that of the $bc$ and $ad$ lines, at $(\tfrac{3}{10},\tfrac{3}{10})$: the portfolio $\theta^{0}=(\tfrac{3}{10},\tfrac{3}{10},\tfrac{2}{5})$ is simultaneously indifferent on $bc$ and on $ad$. This interior crossing should not be read as a failure of triplet alignment:
the two conflicts \(bc\) and \(ad\) are not contained in a common triple.
Rather, it is a module-level obstruction. It reappears in Section~\ref{sec:compute_mstar} as a failure of compatibility between the conflicts $bc$ and $ad$, and in Section~\ref{subsec:policy_ex2} as the
failure of module alignment for
\(\operatorname{span}\{\Delta_{bc},\Delta_{ad}\}\).

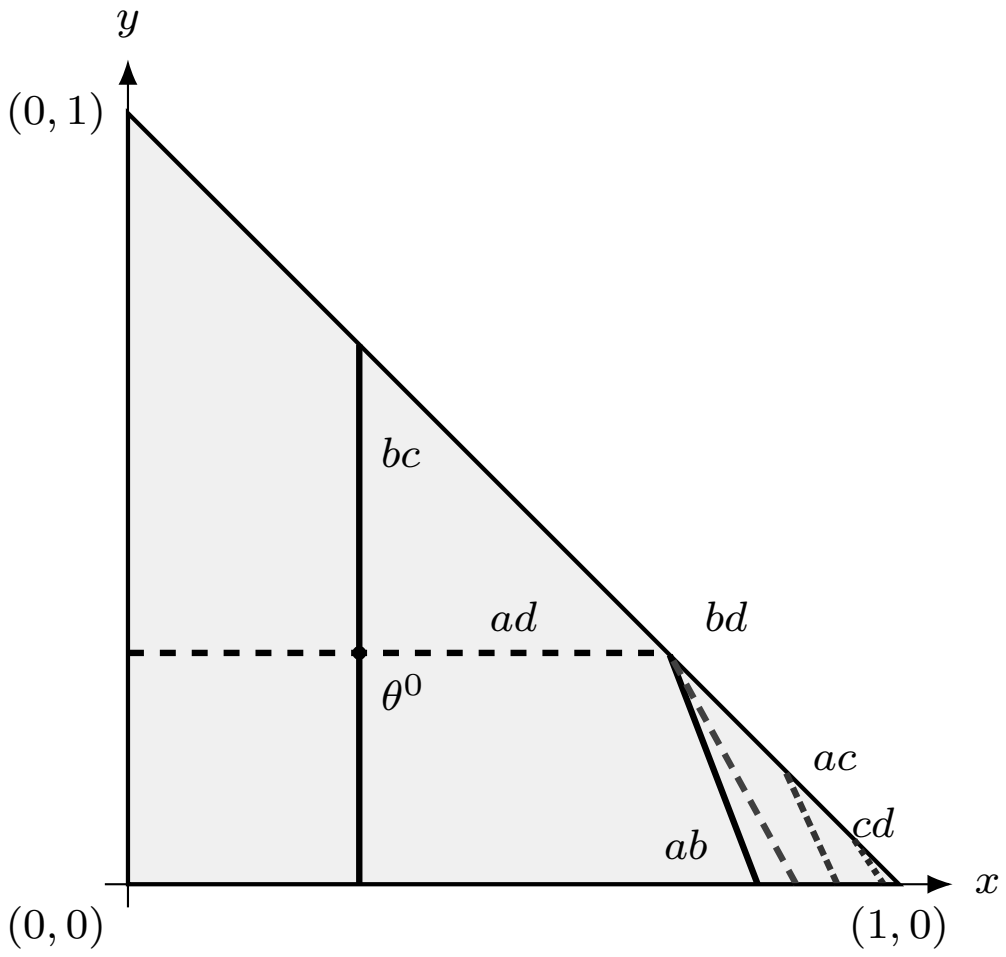
\begin{figure}[!htbp]
\centering
\begin{tikzpicture}[scale=5.1,>=Latex]
  \fill[black!6] (0,0)--(1,0)--(0,1)--cycle;
  \draw[thick] (0,0)--(1,0)--(0,1)--cycle;
  \node[below left] at (0,0) {\scriptsize $(0,0)$};
  \node[below] at (1,0) {\scriptsize $(1,0)$};
  \node[left] at (0,1) {\scriptsize $(0,1)$};
  \draw[very thick,black] (0.3,0)--(0.3,0.7);
  \node[black,right] at (0.3,0.56) {\scriptsize $bc$};
  \draw[very thick,black, dashed] (0,0.3)--(0.7,0.3);
  \node[black,above] at (0.50,0.3) {\scriptsize $ad$};
  \draw[very thick,black] (49/60,0)--(26/37,11/37);
  \node[black,below left] at (0.78,0.10) {\scriptsize $ab$};
  \draw[very thick,black!80, dash pattern=on 2pt off 1pt] (23/25,0)--(23/27,4/27);
  \node[black,right] at (0.86,0.16) {\scriptsize $ac$};
  \draw[very thick,black!75, densely dashed] (13/15,0)--(19/27,8/27);
  \node[black,above right] at (0.72,0.30) {\scriptsize $bd$};
  \draw[very thick,black!85, densely dotted] (49/50,0)--(16/17,1/17);
  \node[black,right] at (0.91,0.08) {\scriptsize $cd$};
  \fill (0.3,0.3) circle (0.009);
  \node[below right] at (0.3,0.3) {\scriptsize $\theta^{0}$};
  \draw[->] (-0.03,0)--(1.07,0) node[right] {\scriptsize $x$};
  \draw[->] (0,-0.03)--(0,1.07) node[above] {\scriptsize $y$};
\end{tikzpicture}
\caption{Pairwise indifference lines in the $(x,y)$-simplex. The unique interior crossing $\theta^{0}$ of the $bc$ and $ad$ lines is the primal witness of the obstruction identified in Section~\ref{subsec:policy_ex2}.}
\label{fig:xy-simplex-lines}
\end{figure}

We consider a three-voter electorate, each voter with mass $\tfrac{1}{3}$:
\[
\theta^{1}=(0,0,1),\qquad
\theta^{2}=\left(\tfrac{2}{5},\tfrac{2}{5},\tfrac{1}{5}\right),\qquad
\theta^{3}=\left(\tfrac{4}{5},\tfrac{1}{10},\tfrac{1}{10}\right).
\]
Their payoffs and induced strict rankings are
\[
\begin{array}{c|cccc|c}
 & a & b & c & d & \text{ranking} \\ \hline
\theta^{1} & \tfrac{23}{5} & -\tfrac{3}{10} & 0 & \tfrac{49}{10} & d\succ a\succ c\succ b \\[1mm]
\theta^{2} & \tfrac{42}{25} & \tfrac{1}{10} & 0 & \tfrac{79}{50} & a\succ d\succ b\succ c \\[1mm]
\theta^{3} & \tfrac{37}{100} & \tfrac{1}{2} & 0 & \tfrac{57}{100} & d\succ b\succ a\succ c
\end{array}
\]
The pairwise majorities are $d\succ a$, $d\succ b$, $d\succ c$, $a\succ b$, $a\succ c$, and $b\succ c$, so the majority relation is transitive with global ranking
\[
d\succ a\succ b\succ c,
\]
a ranking held by none of the three voters.
\par\endgroup

For each triple, the projected voters are ordered by their angle in the
corresponding triplet chart.  The middle voter is the angle median.  The
following table summarizes the four local median calculations:
\[
\begin{array}{c|c|c|c}
\text{triple }T & \text{chart} & \text{angular order}
& \text{angle median and induced ranking} \\ \hline
\{a,b,c\} & (a,b,c)
& \theta^1,\theta^2,\theta^3
& \theta^2:\ a\succ b\succ c \\[1mm]
\{a,b,d\} & (a,b,d)
& \theta^3,\theta^1,\theta^2
& \theta^1:\ d\succ a\succ b \\[1mm]
\{a,c,d\} & (a,c,d)
& \theta^3,\theta^1,\theta^2
& \theta^1:\ d\succ a\succ c \\[1mm]
\{b,c,d\} & (b,c,d)
& \theta^1,\theta^2,\theta^3
& \theta^2:\ d\succ b\succ c
\end{array}
\]
These four local rankings agree on their common pairs and assemble into the
global majority ranking
\[
d\succ a\succ b\succ c.
\]
In this electorate the local angle medians are actual voters: \(\theta^2\)
for \(\{a,b,c\}\) and \(\{b,c,d\}\), and \(\theta^1\) for \(\{a,b,d\}\) and
\(\{a,c,d\}\).  Yet no voter has the complete ranking
\(d\succ a\succ b\succ c\).  The angle median is therefore a local
representative on a triplet plane, not a global median voter.

\clearpage
\linespread{1.6}\selectfont
\section{Policy Dimension}

\label{sec:policydim}

Section~\ref{sec:anglemedian} established that, {under the hypotheses of Theorem~\ref{thm:main}(ii),} triple comparisons admit
an angle-median representation on the triplet plane spanned by adjacent
impact differences.   Throughout this section we maintain the
paper's standing alignment and nondegeneracy assumptions, the latter being that each
triplet plane $S_T$ is two-dimensional (see Section~\ref{subsec:alignment}).  We now
use this geometry to define an \emph{%
endogenous} notion of \emph{policy dimension} and to show that it is one or at least three; Section~\ref{subsec:minmsg} then shows that the modules that define it are the coordinates of a strategy-proof mechanism that takes medians one module at a time.

\subsection{Data matrix and single-crossing modules}

\label{subsec:msg}

\paragraph{The impact-difference matrix.}

Recall there are $N$ alternatives, forming the set $A=\{1,\ldots,N\}$, and define
  $\Delta_{ij}:=\Delta p_i-\Delta p_j\in\mathbb{R}^n$  for $i\neq j$.
Impact vectors and impact differences live in the $n$-dimensional space of wealth
components: the impact vectors   $\Delta p_i\in\mathbb{R}^n$ and the
impact  differences $\Delta_{ij}\in\mathbb{R}^n$ are expressed in the common
$n$-dimensional coordinate system of the $n$ wealth components, while portfolios
live on the simplex   $\Theta\subset\mathbb{R}^n_{+}$  over these same $n$
coordinates.

Collect the  pairwise impact differences, using the canonical orientation
$i<j$,  as rows of a single matrix
\begin{equation*}
P\in\mathbb{R}^{R\times n},\qquad R:=  \frac{N(N-1)}{2}.
 \end{equation*}
  Each  row of $P$   corresponds to exactly one pairwise conflict between two
alternatives. We denote the $r$th row of $P$ by $P_r$.

{Label row $r$ by $ij$ with $i<j$ and $P_r=\Delta_{ij}$. In examples, we identify row sets by their conflict labels.}

\paragraph{From triplet planes to modules.}

Sections~\ref{sec:model}--\ref{sec:anglemedian} studied alignment on the
triplet plane generated by adjacent differences such as $\Delta_{ij}$ and
$\Delta_{jk}$.  The policy dimension asks a different question: how many
rank-two coordinates are needed to organize all rows of $P$?  A module may
therefore contain rows that do not come from one ordered triplet chart.  What
matters is not the labels of the alternatives in those rows, but whether the
assigned rows can be evaluated by one common order of projected portfolio
types.

Formally, fix a two-dimensional subspace $S\subseteq\mathbb{R}^n$ and choose
a basis $B=(v_1,v_2)$ of $S$. Each portfolio $\theta\in\Theta$ restricts to a
linear functional on $S$, represented in this basis by
\begin{equation*}
\pi_{S,B}(\theta)
:=
\bigl(\theta\cdot v_1,\theta\cdot v_2\bigr)\in\mathbb{R}^2 .
\end{equation*}
For each degenerate portfolio $e^s$, $s\in\{1,\ldots,n\}$, write
\begin{equation*}
e^s_{S,B}
:=
\pi_{S,B}(e^s)
=
\bigl(e^s\cdot v_1,e^s\cdot v_2\bigr)
=
(v_{1s},v_{2s})\in\mathbb{R}^2 .
\end{equation*}
The feasible projected type set is
\begin{equation*}
\mathcal Q_{S,B}:=\pi_{S,B}(\Theta)
=
\operatorname{conv}\{e^s_{S,B}:s=1,\ldots,n\}.
\end{equation*}
When the basis is clear, we simply write $\pi_S$, $e^s_S$, and
$\mathcal Q_S$.

We say that $S$ satisfies the \emph{module alignment} condition if there
exists a nonzero vector $h_{S,B}\in\mathbb{R}^2$ such that
\begin{equation}
\label{eq:module_alignment}
e^s_{S,B}\cdot h_{S,B}\geq 0
\qquad\text{for all }s\in\{1,\ldots,n\}.
\end{equation}
Equivalently, the restrictions of all degenerate portfolios to $S$ lie in a
common closed half-plane of the dual plane $S^\ast$. This condition is
basis-invariant: changing the basis of $S$ only applies an invertible linear
transformation to the coordinate representation in $S^\ast$.

Module alignment gives an angular order of projected portfolio types, not an
ordering of alternatives. For each row \(P_r\in S\), the indifference boundary
\[
\{\theta\in\Theta:\theta\cdot P_r=0\}
\]
appears as a line through the origin in \(S^\ast\). The single-crossing content
of a module is that {for each assigned row, the strict preference
can switch at most once along the same angular order.} Thus merely
placing several rows in one two-dimensional subspace is not enough.

To make this explicit, fix an angular order $\preceq_S$ on projected portfolio
types in $\mathcal Q_S$.  A set $U\subseteq\Theta$ is an upper set for
$\preceq_S$ if $\theta\in U$ and $\theta\preceq_S\theta'$ imply
$\theta'\in U$.  A row $P_r\in S$ is single-crossing along $\preceq_S$ if one
of the two sign sets
\begin{equation*}
\{\theta\in\Theta:\theta\cdot P_r\geq 0\}
\qquad\text{or}\qquad
\{\theta\in\Theta:\theta\cdot P_r\leq 0\}
\end{equation*}
is an upper set.  This definition is independent of the arbitrary canonical
orientation used to store the row in $P$: replacing $P_r$ by $-P_r$ simply
interchanges the two sign sets.

\begin{definition}[Single-Crossing Module]
\label{def:sc_module}
A \emph{single-crossing module} is a pair $(S,I)$ such that:
\begin{enumerate}
\item $S\subseteq\mathbb{R}^n$ is a two-dimensional subspace satisfying the
module alignment condition \eqref{eq:module_alignment};
\item $I\subseteq\{1,\ldots,R\}$ is nonempty and $P_r\in S$ for every
$r\in I$.
\end{enumerate}
\end{definition}

\begin{remark}[Single-crossing is automatic]\label{rem:sc3}
{For a fixed alignment certificate, the canonical angular order $\preceq_{S}$ makes every row in $S$ single-crossing (Lemma~\ref{lem:sc3} in Appendix~\ref{app:proofs}). Thus Definition~\ref{def:sc_module} requires no separate single-crossing condition.}
\end{remark}

{Throughout, we fix a certificate for each module and equip it with the corresponding canonical order. The mechanism in Section~\ref{subsec:minmsg} takes medians in these orders.}

\begin{definition}[SCD-Decomposition]
\label{def:scd_decomposition}
A finite collection of single-crossing modules
\begin{equation*}
\{(S_m,I_m)\}_{m=1}^M
\end{equation*}
is a \emph{single-crossing-differences decomposition}, or
\emph{SCD-decomposition}, of $P$ if it covers all rows of $P$:
\begin{equation}
\label{eq:scd_cover}
\{1,\ldots,R\}=\bigcup_{m=1}^M I_m .
\end{equation}
\end{definition}

\begin{definition}[Policy Dimension]
\label{def:policy_dim}
The \emph{policy dimension} is
\begin{equation*}
M^\star
:=
\min\left\{
M:
\text{there exists an SCD-decomposition of $P$ with $M$ modules}
\right\}.
\end{equation*}
An SCD-decomposition attaining $M^\star$ is called a minimal
SCD-decomposition.
\end{definition}

Under the standing alignment and nondegeneracy assumptions, $M^\star$ is
finite.  For each triple $T=\{i,j,k\}$, the triplet plane
\begin{equation*}
S_T=\operatorname{span}\{\Delta_{ij},\Delta_{jk}\}
\end{equation*}
admits the angular order described in Section~\ref{sec:anglemedian}, and the
three comparisons inside $T$ are single-crossing along that order.  Since
there are finitely many triples, taking one module for each distinct triplet
plane gives an SCD-decomposition.

The policy dimension measures the smallest number of {aligned two-dimensional planes}
{needed to cover all impact differences}.  If all rows of $P$ can
be assigned to one module, then $M^\star=1$ and one angular order governs all
conflicts.  If different sets of conflicts require different modules, then
$M^\star>1$.  Thus $M^\star$ is an endogenous dimension computed from the
primitive impact-difference rows of $P$, not imposed ex ante on the type space
or the alternative set.

\begingroup
\renewcommand{\theassumption}{1$^{\ast}$}%
\def\theHassumption{1star}
\addtocounter{assumption}{-1}%
\begin{assumption}[Module median]\label{ass:module_median}
For every single-crossing module $(S,I)$ and every conflict $r\in I$, the comparison $r$ is not an aggregate tie: $F\{\theta:\theta\cdot P_{r}>0\}\neq\tfrac12$.
\end{assumption}%
\endgroup

Assumption~1$^{\ast}$ is not an additional independent restriction. Under alignment and~\textup{(G)}, Assumption~\ref{ass:median} is equivalent to the pairwise no-aggregate-tie condition
\[F\{\theta:\theta\cdot \Delta_{ij}>0\}\neq \frac12 \quad\text{for every } i\neq j .\]
{Indeed, a half split puts positive mass on both strict sides by \textup{(G)}. The cutoff between them is {feasible by the angular interval argument following Definition~\ref{def:anglemedian}} and is itself an angle median with an indifference. Conversely, without a half split, each strict majority sign occupies an interval of angles of mass greater than half, so every median belongs to that interval. Thus all medians induce the same strict ranking. Assumption~1$^{\ast}$ records the same restriction for modules.}

Because a single-crossing module places all of its rows in the \emph{one} plane $S$---$P_{r}\in S$ for every $r\in I$ (Definition~\ref{def:sc_module})---every comparison $\theta\cdot P_{r}$ factors through the single projection $\pi_{S}$, whose kernel is $S^{\perp}$; the conflicts are therefore read off one and the same angular order $\preceq_{S}$ on $S^{\ast}$. {The indifference lines may differ, but they are evaluated along the same order.} A $\preceq_{S}$-median of $F$ is a type with at most half of the mass strictly below it and at most half strictly above it in this order. {Under \textup{(G)} the zero projection is null because $I$ is nonempty. The compact-interval argument following Definition~\ref{def:anglemedian} applies to the projected vertices of $S$ and ensures that a median portfolio exists.}

\begin{lemma}[One module median per aligned module]\label{lem:onemedian}
Let $(S,I)$ be a single-crossing module \textup{(Definition~\ref{def:sc_module})}, and let $F$ satisfy~\textup{(G)} and Assumption~1$^{\ast}$ and admit a $\preceq_{S}$-median. Then \emph{every} $\preceq_{S}$-median $m_{S}$ of $F$ strictly decides every conflict the module covers, and all $\preceq_{S}$-medians agree: for each $r\in I$, the sign of $m_{S}\cdot P_{r}$ equals the strict majority sign of $\theta\cdot P_{r}$. The same module median, {chosen for the fixed order and $F$}, decides every conflict $r\in I$; the sign for a given conflict is the sign of $m_{S}\cdot P_{r}$. For a triplet module $S=S_{T}$, {this module median is an angle median} of $T$.
\end{lemma}

In particular, Lemma~\ref{lem:onemedian} covers the finite electorates of Section~\ref{subsec:minmsg} with no additional hypotheses: for an electorate of odd size $H$ whose members are strict on every pair, the empirical distribution of types satisfies~\textup{(G)} and Assumption~1$^{\ast}$ automatically (with $H$ odd, no pairwise count can split evenly), a $\preceq_{S}$-median exists---the $\lceil H/2\rceil$-th voter when the electorate is listed in weakly increasing order along the module's canonical order, voters tied with her having the same projected direction and making the same comparisons---and that median voter therefore decides every conflict the module covers.

\subsection{One Module or at Least Three}
\label{sec:compute_mstar}
Theorem~\ref{thm:main}{(ii)} is a local median theorem: the majority ranking of each triple is the ranking of that triple's angle median, and Example~\ref{ex:policy_ex2} showed that these local medians need not be the restrictions of any one voter. {The policy dimension $M^{\star}$ counts the minimum number of aligned planes needed to cover these comparisons.} This subsection shows that it is one or at least three, and it characterizes the case $M^{\star}=1$, {in which one median represents the entire majority ranking under the hypotheses of Theorem~\ref{thm:main}(ii),} in two equivalent ways: the impact vectors lie in a common plane, and {every set of pairwise compatible conflicts can be covered by a single module.}

Call two conflicts \emph{compatible} if their rows lie in a common plane satisfying module alignment~\eqref{eq:module_alignment}. {Under the hypotheses of Lemma~\ref{lem:onemedian}, one module median then decides both conflicts.} Two conflicts that share an alternative are always compatible, because their rows span the triplet plane of the three alternatives involved, which is aligned under the standing assumption. Two conflicts $ij$ and $kl$ with four distinct alternatives are compatible whenever their rows are collinear, {as when $ij$ and $kl$ are opposite sides of a parallelogram}, because the aligned triplet plane of $\{i,j,k\}$ contains $\Delta_{ij}$ and hence $\Delta_{kl}$. When the rows are linearly independent, the two conflicts are compatible if and only if $\operatorname{span}\{\Delta_{ij},\Delta_{kl}\}$ satisfies module alignment, which may hold or fail; in Example~\ref{ex:policy_ex2} it fails for $bc$ and $ad$ (Section~\ref{subsec:policy_ex2}). Call a set of conflicts \emph{jointly implementable} if all of its rows lie in one aligned plane, that is, if a single module covers it. Joint implementability implies pairwise compatibility. The condition of interest is the converse.{\footnote{{For each conflict, consider the set of aligned planes containing its impact difference. The converse says that every pairwise intersecting subfamily of these sets has a common element. This is the Helly property.}}}

\begin{samepage}
\begin{proposition}[The policy dimension is one or at least three]
\label{prop:never_two}
\emergencystretch=1.5em 
{Under the standing assumptions, $M^{\star}\neq 2$. Moreover, the following statements are equivalent.
\begin{enumerate}
\item[(i)] $M^{\star}=1$.
\item[(ii)] The impact vectors $\Delta p_{1},\dots,\Delta p_{N}$ lie in a common two-dimensional affine plane of $\mathbb{R}^{n}$.
\item[(iii)] Every pairwise compatible set of conflicts is jointly implementable.
\end{enumerate}}
\end{proposition}
\end{samepage}
{When these conditions hold, the direction plane $S$ of the affine plane in \textup{(ii)}} satisfies module alignment, every pairwise comparison is single-crossing along the canonical order $\preceq_{S}$ of Lemma~\ref{lem:sc3}, and for every portfolio distribution satisfying~\textup{(G)} and Assumption~\ref{ass:median} the majority ranking of $A$ is the ranking of the $\preceq_{S}$-median portfolio: {a representative portfolio exists}. {When they fail, the conflicts involving any given alternative $a\in A$ are pairwise compatible but not jointly implementable.}

The proposition and these consequences are proved in Appendix~\ref{app:proofs}; the idea is as follows. A plane that contains $\Delta_{ij}$ and $\Delta_{jk}$ contains $\Delta_{ik}=\Delta_{ij}+\Delta_{jk}$, so it partitions the alternatives into classes and contains exactly the rows of the conflicts within its classes; {it contains every row exactly when there is a single class.} Two such partitions cannot cover all conflicts between them unless one of them has a single class: if the first plane separates $a$ from $b$, the second must join them, and every other alternative, which the first plane separates from $a$ or from $b$, is joined by the second to one of them and hence to both. So if two modules suffice, one does. {The conflicts involving a given alternative $a$ are pairwise compatible because any two lie in an aligned triplet plane. If~\textup{(iii)} holds, all their rows lie in a single plane, which joins $a$ to every other alternative.} Conversely, if the impact vectors lie in a common plane, its direction plane coincides with every triplet plane, so it is aligned and one module covers all conflicts.

\noindent{\textbf{Lottery comparisons.} When do two functions of type span all utility differences, as in \citet*{Kartik2024}? Evaluating $\theta\mapsto\theta\cdot\Delta_{ij}$ at the simplex vertices recovers $\Delta_{ij}$, and allowing lotteries leaves the span of utility differences unchanged. Thus two functions suffice exactly when the impact vectors lie in a common affine plane. Under our standing assumptions this is the one-module case of Proposition~\ref{prop:never_two}.}

{A single linear index $b\cdot\theta$ determining every lottery comparison, as in \citet{KartikKleiner2026}, requires in addition that the direction plane $S$ contain $\mathbf{1}$. To see why, choose two coordinates that vary independently on $S$. Vectors in $S$ with opposite signs in these coordinates span $S$, and each is proportional to the difference in expected impacts between two lotteries. Its indifference hyperplane cuts the relative interior of the simplex and must coincide there with a level set of the index. Hence each such vector lies in $\operatorname{span}\{\mathbf{1},b\}$, which must therefore equal $S$.}

\filbreak
Coplanarity of $N$ points in $\mathbb{R}^{n}$ is a condition of codimension $(n-2)(N-3)$. It is automatic when $n=2$ or $N=3$, where the proposition has no content, and for $n\geq3$ and $N\geq4$ it fails for all impact profiles outside a closed set of measure zero. {Condition~\textup{(iii)} thus characterizes the one-dimensional case, in which there is nothing to compute.}

The policy dimension is thus a joint property of the impact differences, not a pairwise one: it equals one exactly when the alternatives are coplanar, it is otherwise at least three, and pairwise compatibility of conflicts does not determine it. The four-alternative example of Section~\ref{subsec:policy_ex2} shows that the value three is attained. {\footnote{For $t=1,2,3,4$, compare the impact vectors $(t,t^2,t^3)$ and $(t,t^2,0)$. In both configurations every difference can be oriented to be nonnegative, so all conflicts are pairwise compatible. The affine ranks are three and two, respectively, by the Vandermonde determinant. The policy dimensions are therefore three and one, using the four-alternative bound below.}}

\subsection{The Four-Alternative Example, Continued}
\label{subsec:policy_ex2}

We now return to the primitive impact vectors of Example~\ref{ex:policy_ex2} and compute their policy dimension. The three-voter electorate used there plays no role: $M^{\star}$ is determined only by the geometry of the six impact-difference rows, which we display by their conflict labels $ab,ac,ad,bc,bd,cd$. The value is $M^{\star}=3$, so the bound of Proposition~\ref{prop:never_two} is attained.

The lower bound requires no search over planes. The rows $\Delta_{ab}$, $\Delta_{bc}$ and $\Delta_{cd}$ are linearly independent,
\[
\det[\Delta_{ab}\ \Delta_{bc}\ \Delta_{cd}]
=
\frac{241}{100}\neq 0,
\]
so the four impact vectors are not coplanar, and Proposition~\ref{prop:never_two} gives $M^{\star}\geq3$. For the upper bound, consider the four triplet planes
\[
S_{\{a,b,c\}}=\operatorname{span}\{\Delta_{ab},\Delta_{bc}\},
\qquad
S_{\{a,b,d\}}=\operatorname{span}\{\Delta_{ab},\Delta_{bd}\},
\]
\[
S_{\{a,c,d\}}=\operatorname{span}\{\Delta_{ac},\Delta_{cd}\},
\qquad
S_{\{b,c,d\}}=\operatorname{span}\{\Delta_{bc},\Delta_{cd}\}.
\]
Each of these planes contains the three rows of its triple, and each is module-aligned; explicit alignment certificates, written with respect to the displayed bases, are
\[
h_{abc}=(1,2),\quad
h_{abd}=(-160,-219),\quad
h_{acd}=(-1,-2),\quad
h_{bcd}=(1,-7).
\]
For example, the condition $e^{s}_{S_{\{a,b,c\}},(\Delta_{ab},\Delta_{bc})}\cdot h_{abc}\geq0$ for $s=1,2,3$ reads componentwise $(\tfrac{3}{10},\,2,\,\tfrac{43}{10})\geq0$; the other three certificates are interpreted analogously. Each plane, with the three rows of its triple, therefore satisfies conditions (1) and (2) of Definition~\ref{def:sc_module} and is a single-crossing module; the canonical angular orders (Lemma~\ref{lem:sc3}) are the ones supplied by triplet alignment. The modules of $\{a,b,c\}$, $\{a,b,d\}$ and $\{a,c,d\}$ cover all six conflicts, so $M^{\star}\leq3$. Hence
\[
M^{\star}=3.
\]
Nothing in this computation is special to the example. With four alternatives, the standing assumptions imply $M^{\star}=3$ whenever the impact vectors are not coplanar, and $M^{\star}=1$ otherwise.

\begin{figure}[!htbp]
\centering
\begin{tikzpicture}[scale=4.6,>=Latex]
  \coordinate (qone) at (0.7,-0.3);
  \coordinate (qtwo) at (-0.3,0.7);
  \coordinate (qthree) at (-0.3,-0.3);
  \fill[black!8] (qone)--(qtwo)--(qthree)--cycle;
  \draw[thick,black!65] (qone)--(qtwo)--(qthree)--cycle;
  \draw[very thick,black] (0,-0.38)--(0,0.78);
  \node[black,right] at (0,0.62) {\scriptsize $bc:X=0$};
  \draw[very thick,black, dashed] (-0.38,0)--(0.78,0);
  \node[black,above] at (0.61,0) {\scriptsize $ad:Y=0$};
  \fill (0,0) circle (1.2pt);
  \node[below right] at (0,-0.11) {\scriptsize $0=\pi_{S_{0},B_{0}}(\theta^{0})$};
  \fill[black] (qone) circle (1.7pt);
  \node[below right] at (qone) {\scriptsize $e^{1}$};
  \fill[black] (qtwo) circle (1.7pt);
  \node[above left] at (qtwo) {\scriptsize $e^{2}$};
  \fill[black] (qthree) circle (1.7pt);
  \node[below left] at (qthree) {\scriptsize $e^{3}$};
  \draw[->] (-0.42,-0.42)--(0.82,-0.42) node[right] {\scriptsize $X=\theta\cdot\Delta_{bc}$};
  \draw[->] (-0.42,-0.42)--(-0.42,0.82) node[above] {\scriptsize $Y=\theta\cdot\Delta_{ad}$};
\end{tikzpicture}
\caption{The plane spanned by $\Delta_{bc}$ and $\Delta_{ad}$ is not within-plane aligned: the origin lies in the interior of the projected type set.}
\label{fig:not-module-aligned}
\end{figure}
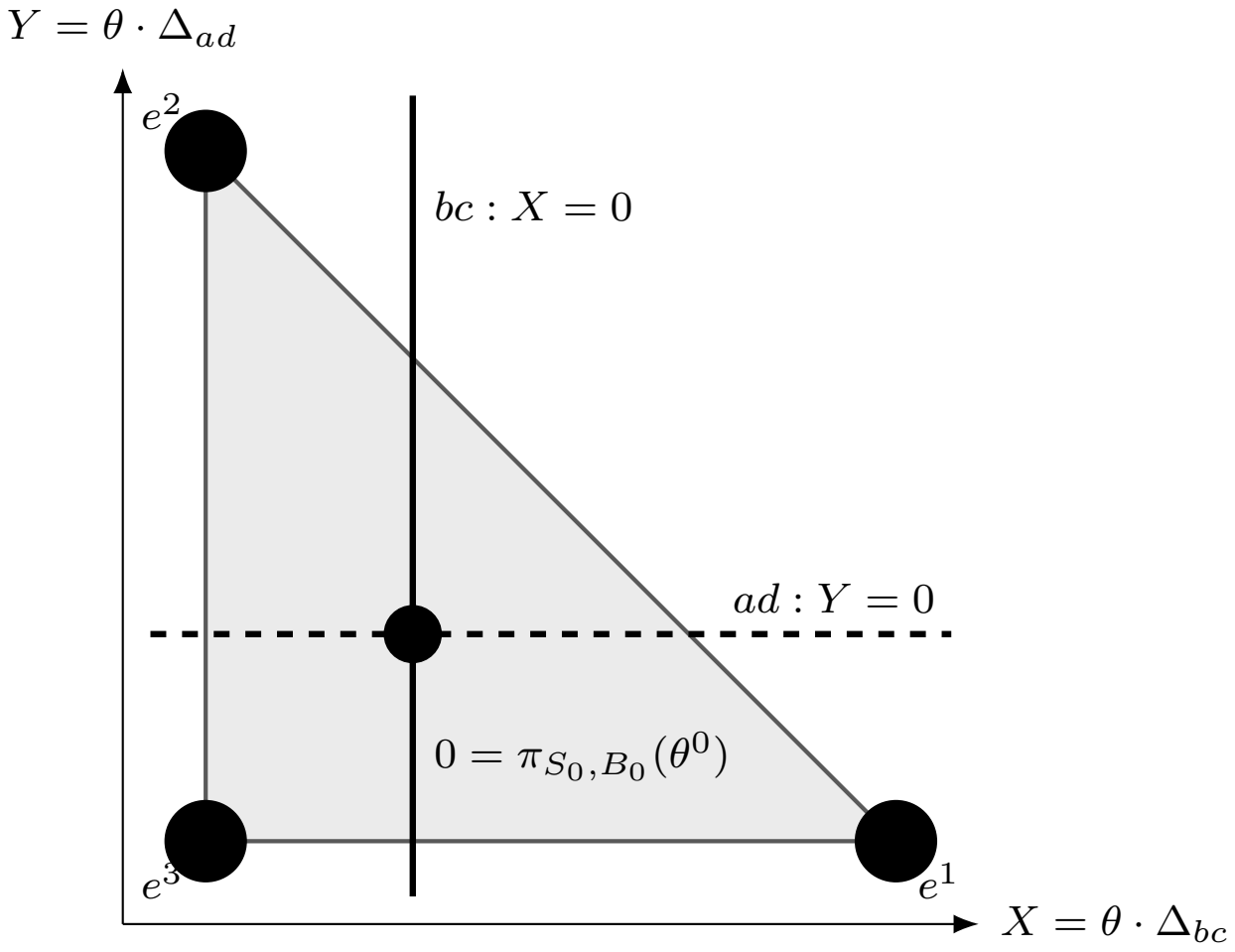

\paragraph{An obstructed pair.}
A plane spanned by two rows that do not belong to a common triple need not be aligned. Consider $S_{0}:=\operatorname{span}\{\Delta_{bc},\Delta_{ad}\}$ with basis $B_{0}=(\Delta_{bc},\Delta_{ad})$---the only plane that could host the two conflicts $bc$ and $ad$ jointly, since the two rows are linearly independent. The degenerate projections are
\[
e^{1}_{S_{0},B_{0}}=\left(\tfrac{7}{10},-\tfrac{3}{10}\right),\qquad
e^{2}_{S_{0},B_{0}}=\left(-\tfrac{3}{10},\tfrac{7}{10}\right),\qquad
e^{3}_{S_{0},B_{0}}=\left(-\tfrac{3}{10},-\tfrac{3}{10}\right),
\]
and
\[
\tfrac{3}{10}\,e^{1}_{S_{0},B_{0}}+\tfrac{3}{10}\,e^{2}_{S_{0},B_{0}}+\tfrac{2}{5}\,e^{3}_{S_{0},B_{0}}=(0,0):
\]
the origin lies in the interior of the projected type set $\mathcal{Q}_{S_{0},B_{0}}$ (Figure~\ref{fig:not-module-aligned}). This is the dual image of the interior crossing $\theta^{0}$ of the $bc$ and $ad$ indifference lines in Figure~\ref{fig:xy-simplex-lines}. If some nonzero $h$ satisfied $e^{s}_{S_{0},B_{0}}\cdot h\geq0$ for all $s$, multiplying the three inequalities by the strictly positive weights above and summing would force all three inner products to zero; since the three projections span $\mathbb{R}^{2}$, this gives $h=0$, a contradiction. Hence $S_{0}$ fails module alignment~\eqref{eq:module_alignment}: the conflicts $bc$ and $ad$ cannot be assigned to one single-crossing module. Spanning a common rank-two plane is therefore not sufficient for joint one-dimensional aggregation: in the terms of Section~\ref{sec:compute_mstar}, the conflicts $bc$ and $ad$ are not compatible.

\FloatBarrier
The example is thus aligned triple by triple and admits an overall transitive majority order, {yet no single order of strict portfolios makes all comparisons single-crossing. Near $\theta^0$ the comparisons $bc$ and $ad$ realize all four strict sign combinations, whereas two cuts of one order yield at most three.} {It also shows why condition~\textup{(iii)} fails. At each alternative,} the three conflicts that involve it are pairwise compatible, but their rows span $\mathbb{R}^{3}$ and lie in no plane.

\clearpage
\linespread{1.38}\selectfont
\section{Modular Median Mechanisms}
\label{subsec:minmsg}

An SCD-decomposition suggests taking medians one module at a time: each conflict is decided by the median voter of a module that contains it, and the alternative that wins all of its conflicts is selected. Throughout this section there are $H$ voters, where $H\geq3$ is odd.\footnote{In a continuum of voters no single voter is pivotal, so strategy-proofness is vacuous there. The majority comparisons of a finite electorate are those of the empirical distribution of its portfolios, which satisfies~\textup{(G)} and Assumption~1$^{\ast}$ because $H$ is odd and the portfolios are strict (see the discussion following Lemma~\ref{lem:onemedian}).} A portfolio $\theta\in\Theta$ is \emph{strict} if $\theta\cdot\Delta_{ij}\neq0$ for every pair $i\neq j$; it then induces a strict ranking $\succ_{\theta}$ of $A$. The set of strict portfolios is denoted by $\Theta^{\circ}$, and every voter holds a strict portfolio. Nondegeneracy is maintained; alignment is assumed only where stated.

Let $(S_m,I_m)$ be a single-crossing module. The \emph{coordinate} of a strict portfolio $\theta$ in this module is the angle $\varphi_m(\theta)\in[0,\pi]$ of the direction of the projection $\pi_{S_m}(\theta)$, measured along the half-circle of directions on which Lemma~\ref{lem:sc3} constructs the canonical order $\preceq_{S_m}$, so that $\theta\preceq_{S_m}\theta'$ if and only if $\varphi_m(\theta)\leq\varphi_m(\theta')$. It is well defined: the projection of a strict portfolio is not zero, because a portfolio whose projection is zero is indifferent in every conflict of the module. Two strict portfolios with the same coordinate have projections that are positive multiples of each other, so the coordinate $\varphi_m(\theta)$ determines how $\theta$ ranks the two alternatives of each conflict in $I_m$.

\begin{definition}[Modular median mechanism]
\label{def:modular-median-mechanism}\label{def:coherent-modular-messages}
\emergencystretch=1.5em 
Fix an SCD-decomposition $\{(S_m,I_m)\}_{m=1}^{M}$ and an \emph{assignment} of each conflict to a module that contains its row. Every voter reports a strict portfolio. At a profile $d=(\theta^{1},\ldots,\theta^{H})$ of reports:
\begin{enumerate}
\item[(a)] a \emph{median voter} of module $m$ is a voter $h$ whose coordinate $\varphi_m(\theta^{h})$ is the median of $\varphi_m(\theta^{1}),\ldots,\varphi_m(\theta^{H})$;
\item[(b)] each conflict $ij$ is decided by a median voter $h$ of its module: $i\succ_{d}j$ if $i\succ_{\theta^{h}}j$, and $j\succ_{d}i$ otherwise;
\item[(c)] the \emph{outcome} $f(d)$ is the alternative $i$ with $i\succ_{d}j$ for every $j\neq i$, if there is one.
\end{enumerate}
\end{definition}
Since $H$ is odd, every module has a median voter. It may have several, but they have the same coordinate and therefore decide each conflict of the module in the same way, so $\succ_{d}$ is well defined. Exactly one of $i\succ_{d}j$ and $j\succ_{d}i$ holds for each pair, so at most one alternative wins all of its conflicts; if none does, $f(d)$ does not exist. The mechanism uses a report only through its $M$ coordinates, and it takes the median of each. Reports are subject to \emph{coherence}: the $M$ coordinates of a report are those of one portfolio, and a voter cannot choose them independently of one another.

A \emph{Condorcet winner} at a profile is an alternative $i$ such that, for every $j\neq i$, more than half of the reports rank $i$ above $j$. The mechanism is \emph{strategy-proof} if $f(d)$ exists at every profile and no voter can gain by misreporting, whatever the others report: there are no profile $d$, voter $h$ and report $\hat\theta^{h}\in\Theta^{\circ}$ such that
\[
f\bigl(\hat\theta^{h},d^{-h}\bigr)\ \succ_{\theta^{h}}\ f(d),
\]
where $(\hat\theta^{h},d^{-h})$ is the profile $d$ with the report of voter $h$ replaced by $\hat\theta^{h}$. It is \emph{group strategy-proof} if the same holds for coalitions: there are no profile $d$, nonempty set $C$ of voters and reports $\hat\theta^{h}\in\Theta^{\circ}$, $h\in C$, such that every member $h$ of $C$ strictly prefers, according to $\succ_{\theta^{h}}$, the outcome when the members of $C$ report $(\hat\theta^{h})_{h\in C}$ to $f(d)$.\footnote{{An alternative definition rules out joint misreports that make all coalition members weakly better off and at least one strictly better off. The two definitions coincide here because a strict gain requires a change of outcome and no voter is indifferent between distinct alternatives.}}

Two properties of the mechanism are already known. First, \emph{medians are majorities}. By Lemma~\ref{lem:onemedian}, applied to the empirical distribution of the reports, a median voter of a module ranks the two alternatives of each conflict of the module as more than half of the voters do. Hence $i\succ_{d}j$ if and only if more than half of the reports rank $i$ above $j$. The decisions, and the outcome when it exists, are therefore the same for every SCD-decomposition and every assignment, and the outcome is the Condorcet winner. None of this uses the alignment of the impact vectors: Lemma~\ref{lem:onemedian} concerns a single module. Second, \emph{alignment gives transitivity}. If the impact vectors are aligned, then by Theorem~\ref{thm:main} the majority decisions of an odd number of strict voters contain no cycle, so $\succ_{d}$ is a strict ranking of $A$ at every profile and its top alternative is the outcome; without alignment, $\succ_{d}$ cycles at some profile.\footnote{The mechanism is defined whether or not the impact vectors are aligned, because every row $P_{r}$ lies in a plane satisfying module alignment~\eqref{eq:module_alignment}: take the plane spanned by $P_{r}$ and a nonnegative vector $w\neq0$ that is not a multiple of $P_{r}$; in the basis $(P_{r},w)$ the vector $(0,1)$ is a certificate. If the impact vectors are not aligned, the proof of Theorem~\ref{thm:main} gives a triple $\{i,j,k\}$ and three portfolios, which can be taken strict, that rank it $i\succ j\succ k$, $j\succ k\succ i$ and $k\succ i\succ j$. When $(H-1)/2$ voters report the first, $(H-1)/2$ the second and one the third, the decisions cycle on the triple. An alternative outside the triple may still win all of its conflicts, so the outcome may nevertheless exist.} The next theorem, proved in Appendix~\ref{app:proofs}, adds incentive compatibility. It is the second main result of the paper.
\begin{theorem}[Modular median mechanisms]
\label{thm:modular}
\emergencystretch=1.5em 
Let $H\geq3$ be odd, and let the impact vectors be nondegenerate and aligned. For every SCD-decomposition and every assignment, the modular median mechanism is strategy-proof and group strategy-proof.
\end{theorem}

\linespread{1.50}\selectfont
The proof is the Condorcet-winner argument \citep[Lemma~10.3]{Moulin1988}. {If every member of a coalition prefers $y$ to the Condorcet winner $x$, more than half of all voters rank $x$ above $y$ and are outside the coalition. Their reports remain unchanged. Hence the coalition cannot make $y$ win.} Two points should be kept apart. Within a module, single crossing makes the median voter decisive conflict by conflict, but this does not by itself make the choice of an alternative strategy-proof, because {a misreport can change the sender's coordinates in several modules at once}; the argument is global and rests on Theorem~\ref{thm:main}. And coherence is what makes the argument available: every report is a portfolio, so the decisions at every profile are the majority comparisons of a profile of rankings, whereas coordinates chosen independently of one another need not come from any ranking.

{
\begin{remark}[Necessity of alignment]
Under alignment, the modular median mechanism is anonymous and unanimous. For odd $H\geq3$, alignment is also necessary for every nonempty subset of alternatives to admit an anonymous, unanimous, deterministic strategy-proof rule. Without alignment, some triple admits all six strict rankings. Choose one strict portfolio per ranking and restrict each voter to these six reports. The induced rule remains anonymous and strategy-proof, and unanimity makes it onto. By \citet{Gibbard1973} and \citet{Satterthwaite1975}, it must be dictatorial, contradicting anonymity.
\end{remark}
}

{The policy dimension $M^{\star}$ is the minimum number of aligned plane coordinates in Definition~\ref{def:modular-median-mechanism}.} When $M^{\star}=1$ (Proposition~\ref{prop:never_two}), a single coordinate suffices, and the outcome is the best alternative of its median voter. When $M^{\star}$ exceeds $n-1$, these coordinates are not a shorter message than the portfolio itself: the content of the decomposition is structural, each conflict being decided by a one-dimensional median, rather than a saving in communication.

{The proof of Theorem~\ref{thm:modular} extends to any collection of complete preorders of strict portfolios along which the assigned conflicts are single-crossing. Each median voter still agrees with the majority on every assigned pair, and Theorem~\ref{thm:main} gives transitivity under alignment.}

\linespread{1.35}\selectfont
\begin{remark}[Two orders and three planes]
\label{rem:nonplanar}
{In Example~\ref{ex:policy_ex2}, two orders of strict portfolios are necessary and sufficient to make each conflict single-crossing in at least one order. The minimum number of aligned plane modules is three.}
\end{remark}

{Section~\ref{subsec:policy_ex2} rules out a single order. To see why two suffice, write $\theta=(x,y,1-x-y)$. The sets $\{a\succ d\}=\{y>\tfrac{3}{10}\}$, $\{a\succ b\}=\{6x+\tfrac{23}{10}y<\tfrac{49}{10}\}$ and $\{a\succ c\}=\{5x+\tfrac{23}{10}y<\tfrac{23}{5}\}$ are nested in the displayed order.\footnote{If $y>0.3$, then $6x+2.3y\le 6-3.7y<4.89$. If $a\succ b$ and $x\ge0.3$, then $b$ is weakly preferred to $c$. For $x<0.3$, $5x+2.3y\le 2.3+2.7x<3.11$, so $a\succ c$ in either case.} Ordering strict types by the number of these sets to which they belong makes all three comparisons involving $a$ single-crossing, even though $\Delta_{ab},\Delta_{ac},\Delta_{ad}$ span $\mathbb{R}^{3}$. The angular order of the triplet plane $S_{\{b,c,d\}}$ covers the remaining comparisons $bc$, $bd$ and $cd$.}

\noindent{\textbf{Generalized median voter schemes.} On a product of integer intervals with multidimensional single-peaked preferences, \citet{BarberaGulStacchetti1993} show that the onto strategy-proof rules are precisely the generalized median voter schemes. Each generalized median determines a coordinate of the chosen alternative \citep[see also][]{Moulin1980,BorderJordan1983,GershkovMoldovanuShi2020}. Theorem~\ref{thm:modular} establishes group strategy-proofness for one anonymous rule in which median voters decide pairwise comparisons.}

{With an odd electorate, the ordinary coordinatewise median selects the Condorcet winner whenever one exists. It defeats every alternative differing in a single coordinate, but may lose to one differing in several coordinates. Even on $\{0,1\}^{2}$, two of three voters can gain by jointly misreporting their ideal points.\footnote{Any point with a nonmedian coordinate loses a majority vote to the point obtained by replacing that coordinate with its median. For ideal points $(1,0),(0,1),(0,0)$, the outcome is $(0,0)$. If the first two voters prefer $(1,1)$, both gain by reporting $(1,1)$.} Our modular medians recover every pairwise majority comparison. Alignment makes these comparisons transitive and thereby guarantees a Condorcet winner at every report profile. This stronger majority property underlies the group strategy-proofness of our mechanism.}

\begin{remark}[Phantom voters]
\label{rem:phantoms}
{Under alignment, adding the same fixed strict portfolios to every module preserves group strategy-proofness if the augmented electorate is odd. The mechanism selects the Condorcet winner of that electorate, so the proof of Theorem~\ref{thm:modular} still applies. Independently chosen phantom coordinates can produce a cycle.\footnote{In Example~\ref{ex:policy_ex2}, take one module per pair and real reports $e^1,e^2,e^3$. Add two copies of the $e^2$ coordinate for $ab$ and two of the $e^1$ coordinate for each of $bc$ and $ac$. The decisions give $a\succ b\succ c\succ a$ regardless of the phantom coordinates for the other pairs.}}
\end{remark}

\fussy

\clearpage
\linespread{1.6}\selectfont
\appendix
\section{Proofs}\label{app:proofs}

\begin{proof}[Proof of Theorem~\ref{thm:main}]
{\textbf{Alignment implies acyclicity.} First consider an odd electorate of strict portfolios. On an aligned triple, order the voters by their projected directions as in Definition~\ref{def:anglemedian}. Each indifference line meets the closed semicircle either at a single interior direction or at both endpoints. In the first case the strict signs switch at most once. In the second case all strict voters have the same sign. The middle voter therefore agrees with the majority on all three pairs. Each triple is transitive, so the majority tournament is acyclic by Lemma~2.

Now let $F$ be arbitrary. Partition the simplex into finitely many cells according to all pairwise signs, including zeros. Choose one representative from each positive-mass cell and give it the cell's mass. A strict portfolio exists because finitely many proper indifference hyperplanes cannot cover the simplex. Move each representative slightly toward this portfolio, breaking all ties while preserving every strict comparison. No original strict majority loses support. Approximate the resulting weights by frequencies with a common odd denominator, chosen large enough to preserve the finitely many strict majority margins. The resulting acyclic tournament contains every original strict majority edge. Hence the original strict relation is acyclic.

\textbf{Angle-median representation.} Under \textup{(G)}, zero projections and pairwise indifferences are null. For each pair, a half split would make the intervening cutoff an attainable median direction with an indifference, contrary to Assumption~\ref{ass:median}. Thus one strict sign has mass greater than half. Its directions form an interval by the two cases above. Every angle median lies in that interval, since a direction outside it has more than half the mass strictly on one side. This proves (ii) simultaneously for the three pairs.

\textbf{Necessity of alignment.}}
Suppose instead that the impact vectors are not aligned. Then, for some
triple $T=\{i,j,k\}$ there exists no nonzero $h_{\tau}\in\mathbb{R}^{2}$ such
that
\begin{equation*}
e^{s}_{\tau}\cdot h_{\tau}\geq0\qquad\text{for all }s\in\{1,\dots,n\}.
\end{equation*}
Equivalently, $\{e^{s}_{\tau}\}_{s=1}^{n}$ is not contained in any closed
half-plane through the origin.
Because the projections $\{e^{s}_{\tau}\}_{s=1}^{n}$ span the nondegenerate
plane $S_{T}^{\ast}$, no nonzero $h_{\tau}$ is orthogonal to all of them, so the
failure of alignment is exactly the failure of the semipositive alternative
``$e^{s}_{\tau}\cdot h_{\tau}\ge0$ for all $s$, with strict inequality for
some~$s$''. By Stiemke's Theorem of the Alternative, this failure is equivalent
to the existence of a \emph{strictly positive} vector $w\in\mathbb{R}^{n}_{++}$
with $\sum_{s=1}^{n}w_{s}\,e^{s}_{\tau}=0$; in particular $0$ lies in the
interior of $\mathrm{conv}\{e^{s}_{\tau}\}$ in $S_{T}^{\ast}$.
Let $\theta:=w/\sum_{s}w_{s}\in\Theta$ be the associated
portfolio, which lies in the {relative} interior of $\Theta$. By linearity of the
projection $\theta\mapsto\theta_{\tau}$, the identity above is equivalent to
\begin{equation*}
\theta\cdot\Delta_{ij}=\theta\cdot\Delta_{jk}=0,
\end{equation*}
so $\theta_{\tau}$ lies at the intersection of the indifference lines for $%
(i,j) $ and $(j,k)$ in the dual plane. Since $0$ is an interior point of $%
\mathrm{conv}\{e^{s}_{\tau}\}=\pi_{\tau}(\Theta)$, {a ball of some radius $\delta>0$ about $0$ is contained in} $%
\pi_{\tau}(\Theta)$. The three indifference lines for $(i,j)$, $(j,k)$, and $(k,i)$ partition a neighborhood of $0$ into six angular sectors. Among these, the three \emph{rotation} sectors---supporting $i\succ j\succ k$, $j\succ k\succ i$, and $k\succ i\succ j$---lie respectively in the half-planes $U_{1}=\{i\succ j\}$, $U_{2}=\{j\succ k\}$, $U_{3}=\{k\succ i\}$, and each rotation sector is contained in exactly two of $U_{1},U_{2},U_{3}$. {Choose one sufficiently small nonzero point in each rotation sector and lift it to a portfolio. Perturb the three portfolios slightly to avoid all pairwise indifferences while preserving the three strict rankings on $T$. Giving each portfolio mass $1/3$ yields {$F_{i\succ j}=F_{j\succ k}=F_{k\succ i}=2/3$}, a strict majority cycle.}
\end{proof}

The next lemma, invoked in Remark~\ref{rem:sc3}, constructs the canonical order attached to every single-crossing module: conditions (1) and (2) of Definition~\ref{def:sc_module} already deliver one angular order along which all covered rows are single-crossing.

\begingroup
\renewcommand{\thelemma}{A}

\begin{lemma}[Canonical single-crossing order on an aligned plane]\label{lem:sc3}
Let $S\subseteq\mathbb{R}^{n}$ be a two-dimensional subspace satisfying the module alignment condition~\eqref{eq:module_alignment}, with certificate $h_{S,B}$ for a basis $B$ of $S$. Then there exists an angular order $\preceq_{S}$ on projected portfolio types---a complete preorder on $\Theta$ in which types whose projections have a common direction are tied---constructed from $S$ and $h_{S,B}$ alone, such that every row $P_{r}\in S$ is single-crossing along $\preceq_{S}$. In particular, every pair $(S,I)$ with $I\subseteq\{1,\ldots,R\}$ nonempty and $P_{r}\in S$ for all $r\in I$ is a single-crossing module (Definition~\ref{def:sc_module}); we call $\preceq_{S}$ its \emph{canonical order} (relative to the chosen certificate).
\end{lemma}

\endgroup

\begin{proof}
Write $\pi_{S}=\pi_{S,B}$. Since every row under consideration lies in $S$, the sign of $\theta\cdot P_{r}$ depends on $\theta$ only through $\pi_{S}(\theta)$; consequently each of the two sign sets $\{\theta:\theta\cdot P_{r}\geq0\}$ and $\{\theta:\theta\cdot P_{r}\leq0\}$ is a union of $\pi_{S}$-fibers, and within a fiber all types receive the same sign for every row in $S$.

\emph{Construction of the order.} By~\eqref{eq:module_alignment}, every nonzero projection $\pi_{S}(\theta)$ has its direction in the closed arc
\[
\Gamma:=\{x\in S^{\ast}:x\cdot h_{S,B}\geq0,\ \lVert x\rVert=1\},
\]
of angular length $\pi$. Order the types with $\pi_{S}(\theta)\neq0$ by the increasing angle of their directions along $\Gamma$, with types whose projections have a common direction tied: such projections are positive multiples of one another, so tied types receive the same sign on every row in $S$. Place the types with $\pi_{S}(\theta)=0$, if any, above all others, tied with one another. Such zero-projection types can occur under module alignment---for instance when some component satisfies $e^{s}_{S,B}=0$, or when the projected degenerate portfolios contain the two antipodal boundary directions of $\Gamma$, so that $0\in\mathcal{Q}_{S,B}$---and they satisfy $\theta\cdot P_{r}=0$ for every row $P_{r}\in S$, hence belong to both sign sets of every comparison. Call the resulting complete preorder $\preceq_{S}$; it depends only on $S$ and $h_{S,B}$, not on any row.

\emph{Single crossing of each row.} Fix a row $P_{r}\in S$. Its indifference set $\{x\in S^{\ast}:x\cdot P_{r}=0\}$ is a line through the origin, whose two antipodal unit directions meet $\Gamma$ in exactly one of the following {two ways}.

\emph{Case (a): exactly one direction of the line lies in $\Gamma$.} That direction lies in {the open arc of $\Gamma$}: if it were an endpoint, its antipode---the other endpoint of $\Gamma$---would also lie on the line, contradicting uniqueness. Hence $\theta\cdot P_{r}$ carries one strict sign on the subarc of $\Gamma$ before this cutoff direction, is zero on the cutoff, and carries the opposite strict sign on the subarc after it. Let $U$ be the sign set matching the later subarc; $U$ consists of the types projecting into the later subarc, the types projecting onto the cutoff direction, and the zero-projection types. Since $\preceq_{S}$ lists the earlier subarc, then the cutoff direction, then the later subarc, then the zero projections, every type weakly above a member of $U$ is again in $U$; thus $U$ is an upper set.

\emph{Case (b): both directions of the line lie in $\Gamma$.} Since the endpoints of $\Gamma$ are the only antipodal pair it contains, the line is the boundary line of the half-plane and its directions are the endpoints of $\Gamma$. Then $\theta\cdot P_{r}$ has a constant strict sign on {the open arc of $\Gamma$} and vanishes at the two endpoints and at the zero projection, so the sign set matching the interior sign is all of $\Theta$ and is trivially an upper set.

In each case one of the two sign sets is an upper set for $\preceq_{S}$; that is, $P_{r}$ is single-crossing along $\preceq_{S}$. The order was constructed independently of the row, so the same $\preceq_{S}$ serves every row in $S$; in particular, all rows indexed by any nonempty $I$ with $P_{r}\in S$ are single-crossing along this common order.
\end{proof}

\begingroup\linespread{1.52}\selectfont
\begin{proof}[Proof of Lemma~\ref{lem:onemedian}]
Fix $r\in I$. By Definition~\ref{def:sc_module}, $P_{r}\in S$, so the sign of $\theta\cdot P_{r}$ depends on $\theta$ only through $\theta|_{S}\in S^{\ast}$; under~\textup{(G)} the indifference set $\{\theta:\theta\cdot P_{r}=0\}$---which contains every type with $\theta|_{S}=0$---has $F$-measure zero, so the strictly positive and strictly negative sides exhaust the mass. By Lemma~\ref{lem:sc3} (Remark~\ref{rem:sc3}), $P_{r}$ is single-crossing along the module's canonical order $\preceq_{S}$; moreover, by the construction in Lemma~\ref{lem:sc3}, the types with $\theta\cdot P_{r}>0$ occupy a single stretch of that order, so every type with $\theta\cdot P_{r}\leq0$ either precedes all of them or follows all of them. Suppose $F\{\theta:\theta\cdot P_{r}>0\}>\tfrac12$: a type of the first kind then carries more than half the mass strictly above it, and a type of the second kind more than half strictly below it; either way the median inequalities fail, so every $\preceq_{S}$-median satisfies $m_{S}\cdot P_{r}>0$. If instead $F\{\theta:\theta\cdot P_{r}>0\}<\tfrac12$, the symmetric argument gives $m_{S}\cdot P_{r}<0$ for every median. By Assumption~1$^{\ast}$ the comparison is not an aggregate tie, so exactly one case holds and every $\preceq_{S}$-median carries the strict majority sign of $r$. Moreover, $\preceq_{S}$ is constructed from $S$ and an alignment certificate alone, and its medians depend only on $\preceq_{S}$ and $F$; {one and the same median therefore decides every conflict in $I$.} {For $S=S_T$, any change of basis preserves or reverses the order on the feasible arc, and a change of certificate cannot split that arc. Either order gives the same medians. Since zero projections are null under \textup{(G)} and placed last, no such type is a median. The module medians are therefore precisely the angle medians of $T$ (Definition~\ref{def:anglemedian}).}
\end{proof}
\par\endgroup

\begingroup
\linespread{1.28}\selectfont
\setlength{\emergencystretch}{2em}
\setlength{\abovedisplayskip}{4pt}
\setlength{\belowdisplayskip}{4pt}
\setlength{\abovedisplayshortskip}{0pt}
\setlength{\belowdisplayshortskip}{4pt}
\begin{proof}[Proof of Proposition~\ref{prop:never_two}]
\emph{The policy dimension cannot be two.}
{Suppose that two single-crossing modules $(S_1,I_1)$
and $(S_2,I_2)$ cover all rows of $P$, so that
\[
I_1\cup I_2=\{1,\ldots,R\}.
\]
If $S_1$ contains every row of $P$, we are done.
Otherwise, choose $a,b\in A$ such that
$\Delta_{ab}\notin S_1$.
Then $\Delta_{ab}\in S_2$.

For any $c\in A\setminus\{a,b\}$, the identity
\[
\Delta_{ab}=\Delta_{ac}-\Delta_{bc}
\]
implies that $\Delta_{ac}$ and $\Delta_{bc}$ cannot
both belong to $S_1$. Hence at least one of them
belongs to $S_2$. Since $\Delta_{ab}\in S_2$,
the same identity implies that both belong to $S_2$.

Thus $\Delta_{ac}\in S_2$ for every $c\neq a$.
Consequently, for any distinct $c,d\in A\setminus\{a\}$,
\[
\Delta_{cd}=\Delta_{ad}-\Delta_{ac}\in S_2.
\]
It follows that $S_2$ contains every row of $P$.
Since $S_2$ satisfies module alignment,
$(S_2,\{1,\ldots,R\})$ is a single-crossing module
covering all rows of $P$. Hence $M^\star=1$,
which establishes that $M^\star\neq 2$.}

{(i)$\Rightarrow$(iii).} If one module $(S,\{1,\dots,R\})$ covers every conflict, every set of conflicts has all its rows in the aligned plane $S$ and is jointly implementable.

{\textup{(iii)}$\Rightarrow$\textup{(ii)}.}
Fix an alternative $a\in A$. The $N-1$ conflicts
{involving $a$} are pairwise compatible, since any two
of them span an aligned triplet plane.
By \textup{(iii)}, their rows lie in a common
aligned plane $S$. {Hence
\[
\Delta p_b=\Delta p_a-\Delta_{ab}
\in\Delta p_a+S
\qquad\text{for every }b\neq a.
\]
Thus all impact vectors lie in the common
two-dimensional affine plane $\Delta p_a+S$.}

{(ii)$\Rightarrow$(i).} Let the impact vectors lie in $q+S$ with $S$ two-dimensional. Every row lies in $S$, so $S$ contains the triplet plane $S_{T}$ of any triple $T$; both are two-dimensional, so $S=S_{T}$, which satisfies module alignment because $T$ is aligned. Hence $(S,\{1,\dots,R\})$ is a single-crossing module (Definition~\ref{def:sc_module}) covering every conflict, and $M^{\star}=1$.

\emph{The consequences stated after the proposition.} {If (ii) holds, the direction plane $S$ satisfies module alignment, as shown in the proof of (ii)$\Rightarrow$(i).} Lemma~\ref{lem:sc3} gives the canonical order $\preceq_{S}$ along which every row is single-crossing. Lemma~\ref{lem:onemedian}, applied to the module $(S,\{1,\dots,R\})$, shows that every $\preceq_{S}$-median decides every conflict with the strict majority sign, so the majority ranking is the ranking of that median portfolio. {If (ii) fails}, fix $a\in A$. The conflicts that involve $a$ are pairwise compatible, as shown under {(iii)$\Rightarrow$(ii)}, and their rows lie in no common plane $S$: otherwise {all impact vectors would lie in the affine plane $\Delta p_a+S$, contradicting the failure of (ii).}
\end{proof}
\par\endgroup

\begingroup\linespread{1.54}\selectfont
\begin{proof}[Proof of Theorem~\ref{thm:modular}]
Fix an SCD-decomposition $\{(S_m,I_m)\}_{m=1}^{M}$, an assignment and a profile $d=(\theta^{1},\ldots,\theta^{H})$ of strict portfolios.

\emph{Medians are majorities.} Fix a conflict $ij$, with row $P_{r}=\Delta_{ij}$, assigned to module $m$, and let $h^{\ast}$ be a median voter of that module. By Lemma~\ref{lem:sc3}, one of the two sign sets $\{\theta:\theta\cdot P_{r}\geq0\}$ and $\{\theta:\theta\cdot P_{r}\leq0\}$ is an upper set for the canonical order $\preceq_{S_m}$; call it $U$. A strict portfolio lies in exactly one of the two sign sets, so the strict portfolios in $U$ all rank $i$ and $j$ in one way and those outside $U$ in the other. At least $(H+1)/2$ voters $h$ have $\varphi_m(\theta^{h})\geq\varphi_m(\theta^{h^{\ast}})$, that is, $\theta^{h^{\ast}}\preceq_{S_m}\theta^{h}$, and at least $(H+1)/2$ voters $h$ have $\theta^{h}\preceq_{S_m}\theta^{h^{\ast}}$. If $\theta^{h^{\ast}}\in U$, the former all lie in $U$; if not, the latter all lie outside $U$. In both cases more than half of the voters rank $i$ and $j$ as $h^{\ast}$ does. Hence $i\succ_{d}j$ if and only if more than half of the reports rank $i$ above $j$. This is Lemma~\ref{lem:onemedian} for the empirical distribution of the profile; it uses only that the conflicts assigned to a module are single-crossing along its order.

\emph{The outcome is the Condorcet winner.} By the first step, $\succ_{d}$ is the strict majority relation of the profile, and it is complete and asymmetric. {Under alignment the first step applies to each triplet plane, whether or not it occurs in the chosen cover. Thus every triple has the strict ranking of its median voter, as in Theorem~\ref{thm:main}, and no triple cycles.} If $i\succ_{d}j$ and $j\succ_{d}k$, then $k\succ_{d}i$ would complete such a cycle, so $i\succ_{d}k$. The relation $\succ_{d}$ is therefore a strict ranking of the finite set $A$. Its top alternative wins all of its conflicts, so $f(d)$ exists and is the Condorcet winner at $d$.

\emph{Group strategy-proofness.} Strategy-proofness is the case of a one-member coalition. Let $C$ be a nonempty set of voters, and let $\hat d$ be a profile that differs from $d$ only in the reports of the members of $C$. Let $x=f(d)$ and $y=f(\hat d)$, and suppose, toward a contradiction, that every member $h$ of $C$ strictly prefers $y$ to $x$ according to $\succ_{\theta^{h}}$. Then $y\neq x$, and because $x$ is the Condorcet winner at $d$, more than half of the reports in $d$ rank $x$ above $y$. None of these is the report of a member of $C$. The same reports therefore appear in $\hat d$, where more than half of the reports thus rank $x$ above $y$; this contradicts the fact that $y$ is the Condorcet winner at $\hat d$. {The argument uses only that the mechanism selects a Condorcet winner at every profile.}
\end{proof}
\par\endgroup

\clearpage
\begingroup

\linespread{1.5}\selectfont
\renewcommand{\bibsection}{\section*{\refname}\addcontentsline{toc}{section}{\refname}}
\linespread{1.28}\selectfont
\setlength{\bibsep}{4pt}

\endgroup
\bigskip

\end{document}